\PassOptionsToPackage{table}{xcolor}
\documentclass[letterpaper]{article}
\usepackage[preprint]{aaai2027}
\usepackage[hyphens]{url}
\usepackage{graphicx}
\usepackage{natbib}
\usepackage{caption}
\usepackage{amsmath,amssymb,booktabs}
\usepackage{algorithm,algorithmic,multirow,makecell,pifont}

\providecommand{\Description}[1]{}

\title{Fast Training, Faster Inference:\\Mask-Driven Multi-Token Prediction for Speech LLMs}
\author{
    Haoning Xu\textsuperscript{\rm 1,\rm 2},
    Zhaoqing Li\textsuperscript{\rm 1},
    Shuang Liu\textsuperscript{\rm 3},
    Huimeng Wang\textsuperscript{\rm 1},
    Youjun Chen\textsuperscript{\rm 1},\\
    Wenqian Cui\textsuperscript{\rm 1},
    Jiajun Deng\textsuperscript{\rm 2},
    Tianzi Wang\textsuperscript{\rm 1},
    Wang Geng\textsuperscript{\rm 3},
    Xiang Wen\textsuperscript{\rm 2}\corresponding,
    Xunying Liu\textsuperscript{\rm 1}\corresponding
}
\affiliations{
    \textsuperscript{\rm 1}The Chinese University of Hong Kong\\
    \textsuperscript{\rm 2}Tencent Hunyuan\\
    \textsuperscript{\rm 3}Huawei Technologies
}
\begin{document}
\maketitle

\begin{abstract}
Speech language models encode a few seconds of audio as hundreds of acoustic tokens. Predicting several tokens in one forward pass can shorten synthesis, but inserting extra prediction positions during training leaves less room for real speech in each sequence. We introduce Mask-Driven Speech Multi-Token Prediction (MSMTP), which replaces contiguous spans of speech tokens with masks at their original positions. The decoder learns to predict the next real token even where part of its acoustic history is missing. At inference, its native output head predicts up to $K+1$ tokens from the final real position and $K$ appended masks. The decoder commits those predictions directly and removes the masks from its cache. On VocalNet-8B, four epochs took 116 GPU-hours for MSMTP, 161 for the TiDAR speech adaptation and 467 for the YLKF adaptation (seed 2026). On SEED-TTS English and Chinese, generating up to three speech tokens per forward pass ($K=2$) accelerated waveform synthesis by $1.34$--$1.77\times$ over matched autoregressive baselines on an NVIDIA H800. English word and Chinese character error rates rose by 0.25 and 0.10 percentage points on CosyVoice~2, respectively, and by 1.23 and 1.38 points on CosyVoice~3. Mean naturalness scores from five listeners ranged from 4.40 to 4.95 out of five at this setting. MSMTP thus combines lower training cost with faster speech generation in a single model, without a separate draft model or verification stage.
\end{abstract}

\section{Introduction}

In spoken question answering, generating the text of a correct answer solves only part of the problem. The system must still turn the answer into a waveform. Speech codecs represent each second of audio with many discrete tokens, so even a short response can require hundreds of sequential predictions~\cite{cui2025recent,ji2024wavchat,wang2026towards}. The same bottleneck arises in text-to-speech synthesis, where the words are known before decoding begins.

\begin{figure}[t]
\centering
\includegraphics[width=0.38\textwidth]{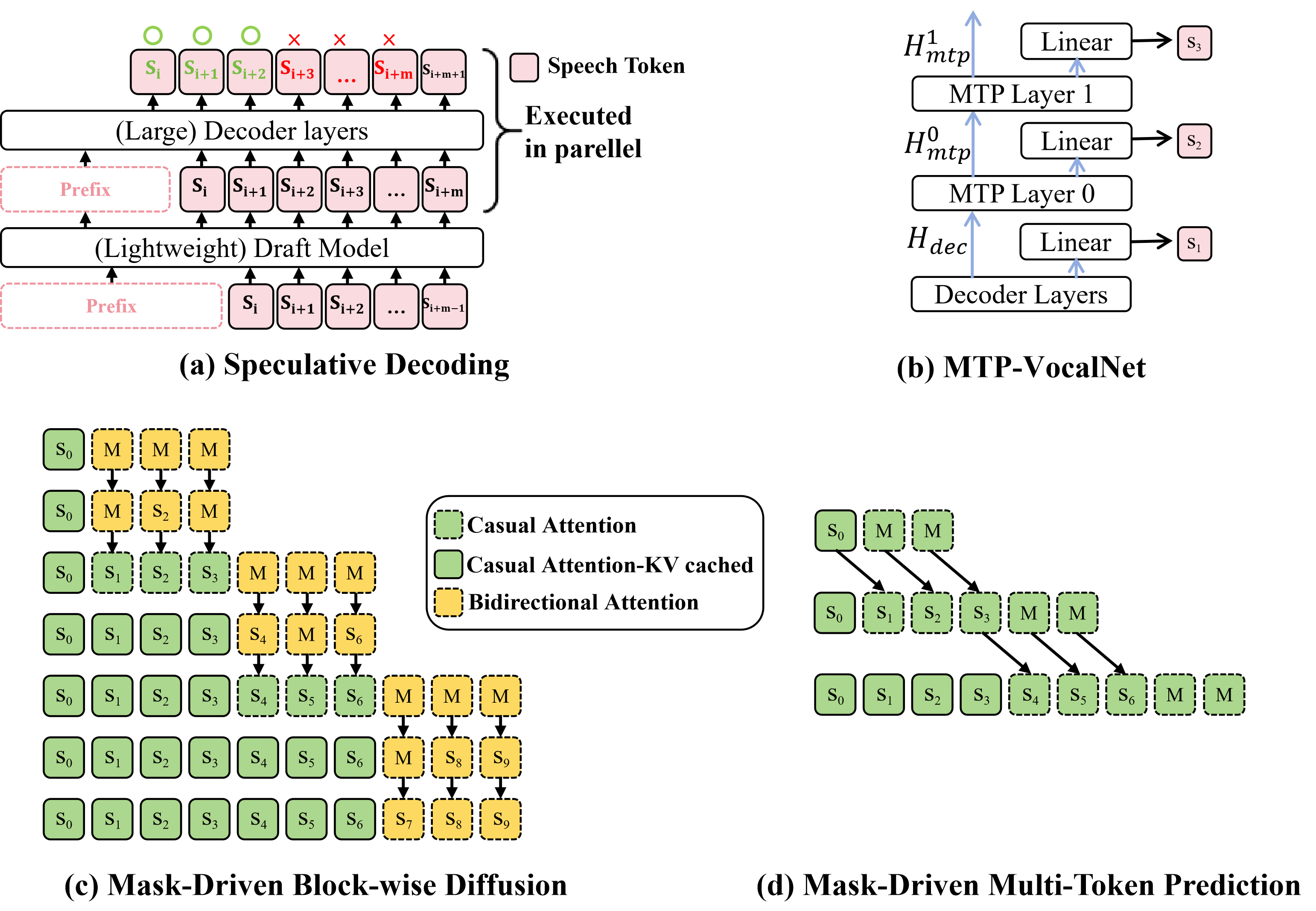}
\normalsize\caption{(a) Speculative decoding~\cite{lin25h_interspeech} uses a lightweight draft model for generation and a larger model for verification. (b) VocalNet's MTP~\cite{wang2025vocalnet} appends blocks to the speech decoder, predicting tokens sequentially from each block's head. (c) block-wise diffusion~\cite{gat2025set} maintains global AR and local NAR properties. (d) YLKF's~\cite{samragh2025your} mask-driven MTP predicts multiple tokens per forward pass using mask placeholders.}
\label{fig:intro}
\end{figure}

\begin{figure}[t]
\centering
\includegraphics[width=0.35\textwidth]{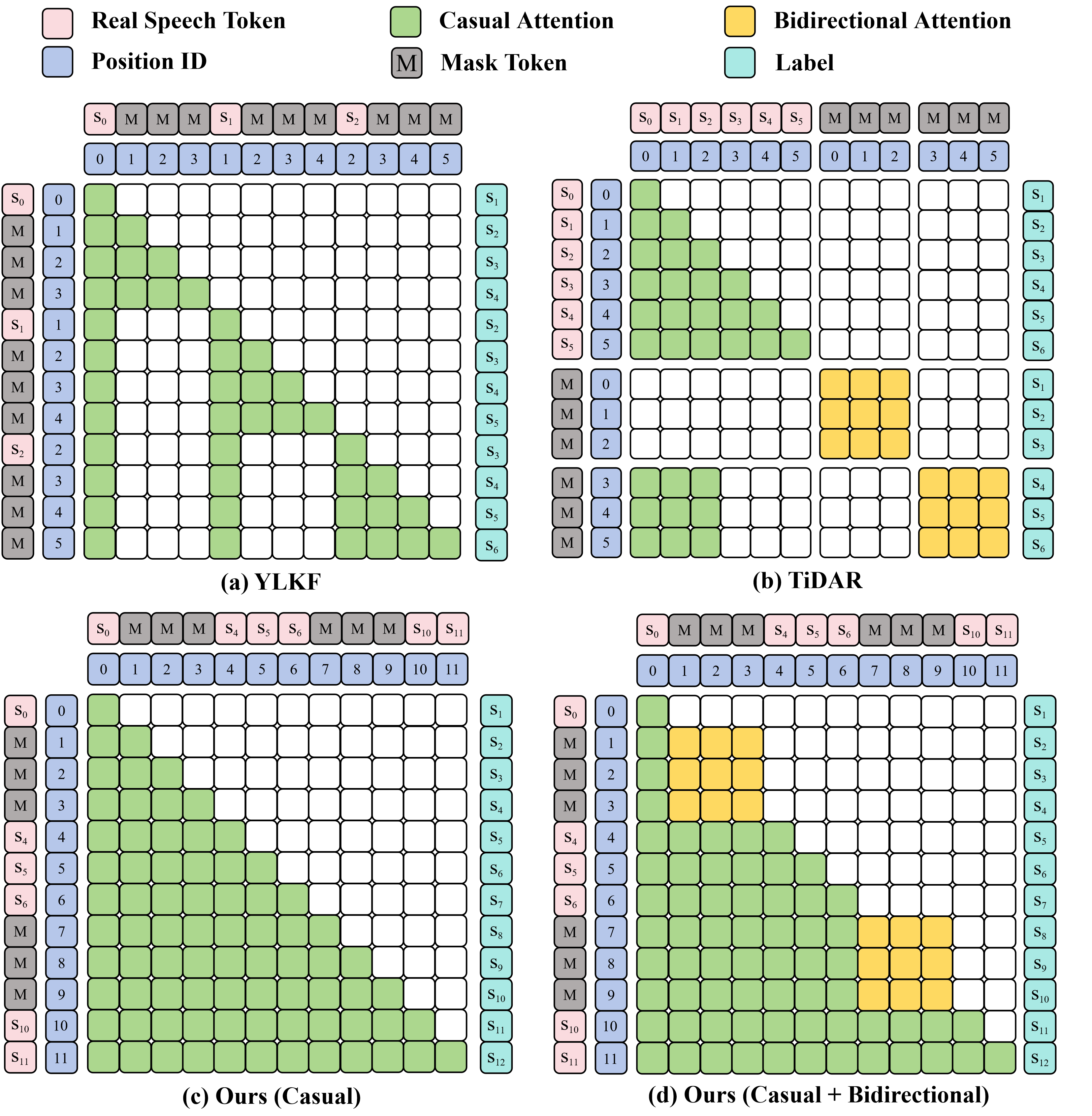}
\normalsize\caption{Comparison of training mask strategies for a block with three probes: (a) YLKF~\cite{samragh2025your} uses global causal attention with a $4\times$ sequence expansion. (b) TiDAR~\cite{liu2025tidar} uses global causal and intra-block bidirectional attention, yielding a $2\times$ expansion. Our random masking strategy supports both (c) strictly causal and (d) intra-block bidirectional attention, strictly maintaining the original $1\times$ sequence length.}
\label{fig:Attention}
\end{figure}

Existing methods move work to different parts of the decoder (Fig.~\ref{fig:intro}). Speculative decoding uses a target model to verify a drafter's proposals~\cite{lin25h_interspeech,li2025fast,wei2025specasr}. Several acoustic continuations may sound plausible, which can lower exact-match acceptance~\cite{li2025robust} and motivates relaxed verification~\cite{gat2025set,segal2025whisper}. Output-side multi-token prediction (MTP) adds modules for future tokens~\cite{wang2025vocalnet,wang2025vocalnetm2,gloeckle2024better,tian2025llasa+}, while block diffusion spends several denoising steps on each block~\cite{cheng2026vocalnetmdm,wang2024towards,wang2025towards}. Mask positions offer another way to predict several tokens in parallel~\cite{samragh2025your,gat2025set,liu2025wedlm,liu2025tidar}. In the TiDAR and YLKF training layouts, however, adding masks lengthens the sequence and reduces the amount of real speech that fits in a fixed context window (Fig.~\ref{fig:Attention}).

Mask-Driven Speech Multi-Token Prediction (MSMTP) trains on sequences of their original length. We replace contiguous spans of $N$ acoustic tokens with masks, keeping their positions and the surrounding real speech. Each position predicts the next real token. This gives the decoder practice predicting through gaps in its history. The masked positions can use separate training heads or share the native head. At inference, we append $K$ masks to the committed prefix. The native head reads the last real position and each mask position in parallel, and the decoder commits up to $K+1$ tokens. Before the next pass, it discards the masks' key--value entries and incorporates the new real tokens. Changing $K$ therefore changes the decoding width while holding the learned weights fixed.

We study six configurations across VocalNet, CosyVoice, Step-Audio~2 mini and GLM-4-Voice. Three findings characterize when the method helps.

\textbf{1) Training efficiency.} On VocalNet-8B, expanded layouts take up to $5.80\times$ as long per step (Table~\ref{tab:layout}). After four epochs, MSMTP uses fewer GPU-hours and has lower word error than the TiDAR and YLKF speech adaptations (Table~\ref{tab:epochs}, seed 2026). Time to convergence remains unknown.

\textbf{2) Prediction with corrupted history.} When half the preceding speech tokens are replaced with random tokens, MSMTP retains 53\% of its clean next-token accuracy, compared with 43\% for each expanded layout (Sec.~\ref{sec:mechanistic}).

\textbf{3) Synthesis speed and fidelity.} At $K=2$, predicting up to three speech tokens per pass speeds up waveform synthesis by $1.71$--$1.77\times$ on CosyVoice~2 and $1.34$--$1.45\times$ on CosyVoice~3 over matched autoregressive baselines (Table~\ref{tab:cv}). On SEED-TTS Chinese, CosyVoice~3's character error rises from 1.211\% to 2.595\% while mean naturalness changes from 4.85 to 4.70. The listening scores alone thus give an incomplete picture of transcription fidelity.

\section{Related Work}

\paragraph{Speculative Decoding in Speech LLMs.}
Text-based speculative decoding~\cite{cai2024medusa,li2025eagle,li2024eagle1} extends to codec speech models~\cite{nguyen2025accelerating}. Many acoustic realizations can encode the same words~\cite{liu-etal-2025-analyzing}, yielding flat prediction distributions~\cite{li2025robust}. Relaxed acceptance can improve throughput~\cite{lin25h_interspeech,li2025fast}. Llasa~\cite{ye2025llasa} provides a common verification target. PARD and PARD-2~\cite{pard,pard2} require a separate drafter and target verification. MSMTP decodes directly with the native head.

\paragraph{Multi-Token Prediction in Speech LLMs.}
Auxiliary heads or decoder blocks predict several future tokens per pass~\cite{wang2025vocalnet,wang2025vocalnetm2,liu2024deepseek,gloeckle2024better,cai2024medusa}. FlashTTS~\cite{flash} and Audio-NSP~\cite{audionsp} provide speech-generation comparisons. Our full-acceptance head control commits every prediction. Complementary work compresses speech foundation models through gated pruning~\cite{xu25e_interspeech,xu2026highperformancefinegrainedsslspeech}, parameter clustering~\cite{xu26h_interspeech}, and low-bit or multi-precision quantization~\cite{li24o_interspeech,li2026multiprecision}.

\paragraph{Mask-based Acceleration in Text LLMs.}
YLKF~\cite{samragh2025your} and block-based decoders~\cite{liu2025tidar,gat2025set,liu2025wedlm} use masks to probe future tokens. Expanded layouts increase training length by $2\times$ or $(N{+}1)\times$. MEAP~\cite{meap} masks inputs for retrieval with a next-token objective. MaskGCT~\cite{maskgct} generates iteratively, and MuToR~\cite{mutor} uses training-only registers. MSMTP trains on multiple future offsets and uses masks at both training and inference.

\section{Methodology}

\begin{figure*}[t]
\centering
\includegraphics[width=0.80\textwidth]{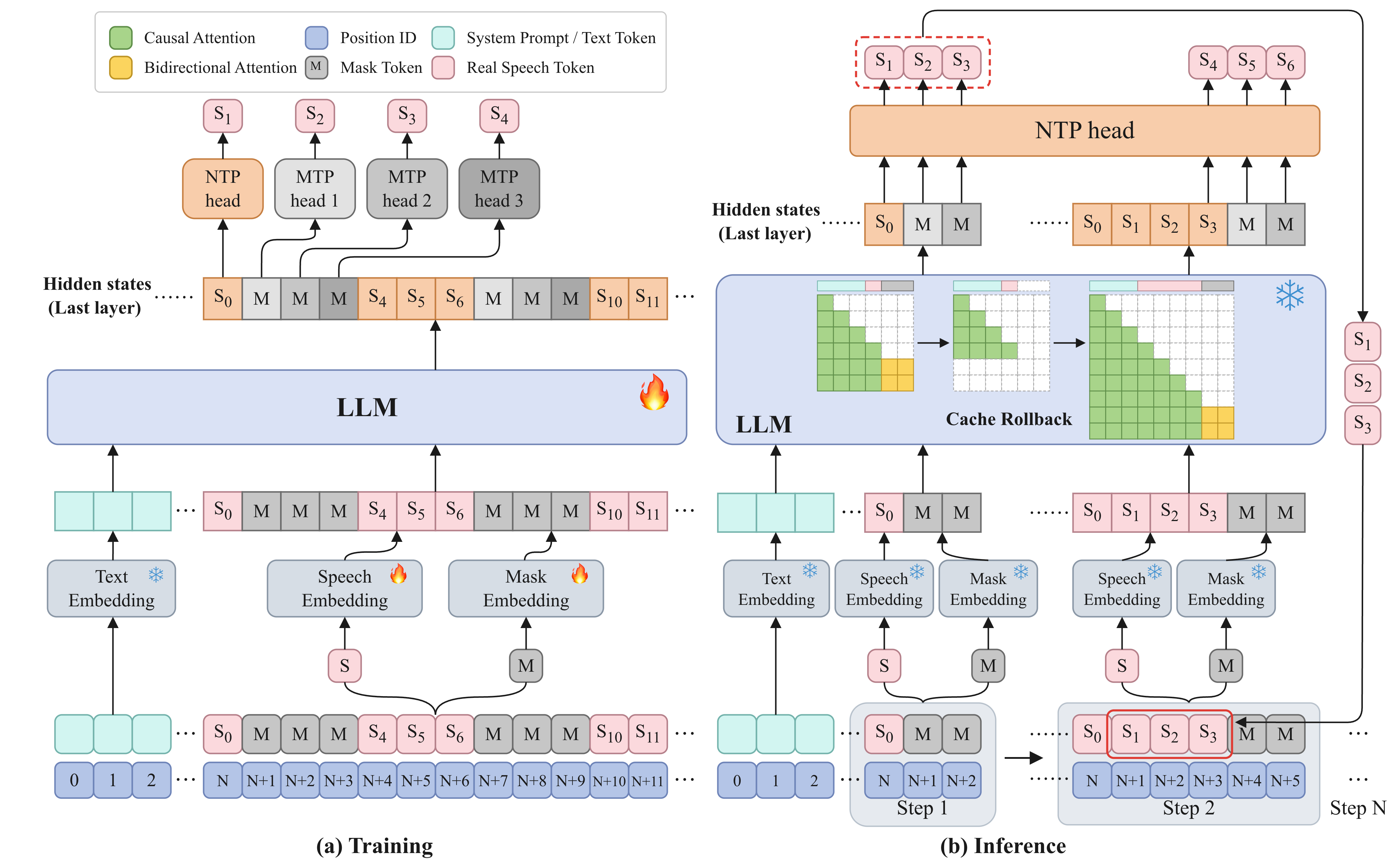}
\normalsize\caption{MSMTP with split training heads. (a) Training. Contiguous real speech tokens are replaced by \texttt{[M]} probes \emph{in place}, so the sequence and its absolute position IDs stay at exactly $1\times$; the backbone and speech/mask embeddings are trainable, and the decoupled heads all predict \emph{real} tokens (native NTP head from each real position, auxiliary MTP heads from the mask probes). (b) Inference. The backbone and embeddings are frozen and the MTP heads are \emph{discarded}: every position is routed through the single native NTP head. Each step appends $K$ mask probes and predicts $K{+}1$ tokens in one pass; the probes' key--value entries are then rolled back and overwritten by the committed real tokens before a fresh block is appended. Green/yellow cells denote causal vs.\ intra-block bidirectional attention; panels show $N{=}3$ (training) and $K{=}2$ (inference).}
\label{fig:Architecture}
\end{figure*}

\subsection{Random Masking Strategy}

As illustrated in Fig.~\ref{fig:Attention} (c-d), we substitute contiguous segments of real tokens with groups of \texttt{[M]} tokens \emph{in place}, so the total sequence length is unchanged.

Given a discrete speech token sequence $\mathbf{x}_{\text{orig}} = [x_1, \dots, x_T]$ and a target global masking ratio $\rho \in (0, 1)$, we form $\tilde{\mathbf{x}}$ by setting the token at absolute position $i$ to:
\begin{equation}
\tilde{x}_i =
\begin{cases}
\texttt{[M]} & \text{if } i \in \mathcal{M}, \\
x_i & \text{otherwise},
\end{cases}
\end{equation}
where $\mathcal{M} \subset \{1, \dots, T\}$ denotes the collection of all position indices covered by masked token blocks.

To construct $\mathcal{M}$ we employ \textit{Dynamic Block Replacement}, masking in contiguous blocks of fixed length $N$. Since ${\approx}\rho T$ tokens are masked in total, the target number of blocks is
\[
G = \left\lfloor \frac{\rho \cdot T}{N} \right\rfloor.
\]
A minimum-gap constraint keeps any two consecutive blocks separated by at least one real acoustic token, preserving the contextual anchors that stable AR generation needs and preventing the sequence from collapsing into unrecoverable masked regions.

\subsection{Optional Intra-Block Bidirectional Attention}

Global attention defaults to a standard lower-triangular causal mask, preserving the AR paradigm. To maximize the predictive capacity of the mask blocks we investigate two configurations localized \textit{within} each block. 1) Causal attention (Fig.~\ref{fig:Attention} (c)): mask tokens keep strict left-to-right visibility and see no future information. 2) Intra-block bidirectional attention (Fig.~\ref{fig:Attention} (d)): we relax the causal constraint only \emph{inside} each block, so mask tokens in the same group attend to one another while global causality remains intact, letting the probes form a cohesive view of the future before decoding.

Fig.~\ref{fig:Attention} illustrates only the attention mask for speech-to-speech modeling. We do not alter the speech-to-text attention mask design for any speech LLMs and TTS models.

\subsection{Universal MTP Architecture: Decoupled Training and Unified Inference}

Our method upgrades a base model (a Speech Decoder in a Speech LLM, or the AR-LLM backbone in a TTS model) into a multi-token generator without permanently altering its core architecture, via a \textit{Decoupled Head Routing} mechanism whose configuration we select by ablation (Section~\ref{sec:ablation}).

\paragraph{Training Phase (NTP head + MTP heads):}

As shown in Fig.~\ref{fig:Architecture} (a), auxiliary projection heads can learn distinct semantic mappings for different future temporal offsets. We define a primary linear head $\mathbf{W}_{real}$ for real tokens, initialized from the pre-trained model's own next-token prediction (NTP) head, and auxiliary linear heads $\{\mathbf{W}_{mask}^n\}_{n=1}^N$ for mask tokens.

Let $\mathbf{h}_i \in \mathbb{R}^d$ be the hidden state at absolute position $i$, taken from the \emph{final} Transformer block of the backbone (no pooling), and $\mathbf{h}_{mask}^n$ the hidden state at the position targeted by the $n$-th auxiliary head. The token probability distribution is computed as:

\begin{equation}
\hat{P}_i^n(\cdot\mid\tilde{\mathbf{x}}_{\mathcal{A}(i)}) = \text{Softmax}\left(\mathbf{W}_{mask}^n \cdot \text{Norm}(\mathbf{h}_{mask}^n)\right)
\end{equation}
Here $\hat{P}_i^n$ is a distribution over the speech vocabulary, $x_{next}^n$ is the target token, $\tilde{\mathbf{x}}_{\mathcal{A}(i)}$ is the masked input at positions $\mathcal{A}(i)$ visible from $i$, and $\text{Norm}(\cdot)$ is the backbone's own pre-head normalization (RMSNorm for LLaMA, LayerNorm for standard Transformers). Real tokens follow the same form with $\mathbf{W}_{real}$.

We compute the standard AR cross-entropy loss $\mathcal{L}_{NTP}$ over real tokens via $\mathbf{W}_{real}$, and aggregate the auxiliary heads' errors into $\mathcal{L}_{MTP}$; the total objective is their weighted sum:

\begin{equation}
\begin{aligned}
\mathcal{L}_{MTP} &= \frac{1}{N} \sum_{n=1}^{N} \text{CE}\left( x_{next}^n, \hat{P}_i^n(\cdot\mid\tilde{\mathbf{x}}_{\mathcal{A}(i)}) \right), \\
\mathcal{L}_{Total} &= \mathcal{L}_{NTP} + \lambda_{MTP} \mathcal{L}_{MTP}
\end{aligned}
\end{equation}
where $\text{CE}(\cdot,\cdot)$ is the standard cross-entropy loss and $\lambda_{MTP}$ balances primary sequence generation against auxiliary future-token prediction. The equation shows the depth-averaged formulation. In the four-epoch VocalNet-8B comparison and the matched CosyVoice runs, the implementation sums the offset-specific mean losses before applying $\lambda_{MTP}$.

\paragraph{Inference Phase (NTP head only):}

The auxiliary heads $\{\mathbf{W}_{mask}^n\}_{n=1}^N$ are discarded at inference. We route the mask-probe hidden states $\mathbf{h}_{mask}^n$ through the NTP head $\mathbf{W}_{real}$ (Fig.~\ref{fig:Architecture} (b)), leaving the backbone layers unchanged. Shared-head training also uses $\mathbf{W}_{real}$ for mask positions during training.

\subsection{Inference Strategy: Dynamic KV Cache Management}

As illustrated in Fig.~\ref{fig:Architecture} (b), we couple parallel decoding with transient Key-Value (KV) cache management. At a step whose context ends with a real token $x_t$, we append $K$ mask tokens, forming $[x_t, \texttt{[M]}_{t+1}^1, \dots, \texttt{[M]}_{t+K}^K]$.

In one forward pass, the NTP head projects all hidden states to logits, predicting $x_{t+1}$ from $x_t$ and, in parallel, $x_{t+2},\dots,x_{t+K+1}$ from the mask probes. The mask entries in the KV cache are ephemeral: before the next step a KV cache rollback deletes their key--value matrices and the cache takes the newly generated real tokens. The direct decoder commits up to $K+1$ predictions subject to the stop rule. No target verification takes place. At $K=0$ the same checkpoint generates one token per forward.

\section{Experiments}

\subsection{Experimental Setup}

We evaluate six model configurations from four architecture families across spoken QA and TTS. For spoken question answering (QA) we use VocalNet-1B/8B~\cite{wang2025vocalnet}, following the VocalNet recipe on Voice-Assistant~\cite{xie2024mini} and Ultra-Chat~\cite{chen2025slam} ($\approx$6,000\,h). For AR-based TTS we integrate into CosyVoice~2 (CosyVoice2-0.5B)~\cite{du2024cosyvoice}, fine-tuned on the full LibriTTS~\cite{zen2019libritts} training set ($555$\,h). Two additional configurations (CosyVoice~3 (Fun-CosyVoice3-0.5B)~\cite{du2025cosyvoice3}, Step-Audio~2 mini (Step-Audio-2-mini)~\cite{wu2025stepaudio2}) use that same corpus at matched budgets. Per VocalNet's recipe our mask-based methods fine-tune \emph{only} the speech projector and decoder, keeping the LLM backbone frozen, so these VocalNet comparisons hold the text answer fixed.

We report WER/CER throughout (Whisper-large-v3~\cite{radford2023robust} for English, Paraformer~\cite{gao2022paraformer} for Chinese; evaluation via UltraEval-Audio~\cite{shi2026ultraeval}). Speech LLMs use OpenAudioBench~\cite{li2025baichuan}, with WER for response alignment and UTMOS~\cite{saeki2022utmos} for acoustics. VocalNet's speech decoders realize a fixed answer text in these comparisons. We measure transcript fidelity and acoustic quality separately. Single-stream GLM-4-Voice~\cite{zeng2024glm} couples text and speech in one AR stream, where parallel decode \emph{can} alter content, so we additionally score spoken answers with a semantic judge there. The TTS backbones are scored on LibriTTS test-clean (UniCATS testset-B~\cite{du2024unicats}: 500 utts, 37 unseen speakers) and SEED-TTS~\cite{anastassiou2024seedttsfamilyhighqualityversatile} (1,088 English and 2,020 Chinese utterances), adding NMOS~\cite{reddy2022dnsmos} and Speaker Similarity (SS; ERes2Net~\cite{chen23o_interspeech} for LibriTTS, WavLM~\cite{chen2022wavlm} for SEED-TTS, per the CosyVoice~2 protocol).

VocalNet uses $\rho{=}30\%$, $\lambda_{MTP}{=}0.1$ and block length $5$ with intra-block bidirectional attention. CosyVoice~2 uses $\lambda_{MTP}{=}0.01$, block length $3$ and causal attention. FT denotes the Vanilla-FT next-token baseline. In the five-epoch CosyVoice runs, both models use causal attention, $N=3$ and matched AdamW fine-tuning. CosyVoice~2 uses split heads. CosyVoice~3 uses shared heads and blocks end-of-speech at draft positions. Both infer with the native head.

\subsection{Training cost and speech quality on VocalNet}

We first isolate the training-stage mask arrangement under a common inference procedure. Table~\ref{tab:layout} compares sequences at $1\times$ (MSMTP), $2\times$ (TiDAR layout) and $6\times$ (YLKF layout at $N=5$). The expanded layouts use memory-constrained settings. The $5.80\times$ figure is the ratio of step times in this control.

\begin{table}[t]\centering
\begin{tabular}{@{}lcc@{}}\toprule
Method & VocalNet-1B & VocalNet-8B\\\midrule
Released & 5.12 / 4.49 / n/a & 3.65 / 4.49 / n/a\\
Vanilla-FT & 4.60 / 4.49 / 1.00 & 3.85 / 4.49 / 1.07\\
TiDAR layout & 4.95 / 4.48 / 1.16 & 4.24 / 4.47 / 1.58\\
YLKF layout & 4.74 / \textbf{4.49} / 4.65 & 3.75 / 4.48 / 5.80\\
MSMTP & \textbf{4.51} / \textbf{4.49} / 1.00 & \textbf{3.22} / \textbf{4.49} / 1.00\\
\bottomrule\end{tabular}
\normalsize\caption{VocalNet layout controls for TiDAR~\cite{liu2025tidar} and YLKF~\cite{samragh2025your}. Cells show WER (\%) / UTMOS / relative step time. WER pools reference words across the four OpenAudioBench tasks. UTMOS is the reported task average. Step times are normalized to MSMTP on each backbone. Released weights have no adaptation-step cost. Bold values compare quality across the three mask layouts.}\label{tab:layout}
\end{table}

We trained TiDAR and YLKF speech adaptations on VocalNet using their method-specific masks and objectives and followed their drafting-and-verification mechanisms in greedy speech decoding. MSMTP decodes directly. Table~\ref{tab:epochs} reports four-epoch endpoints. With training seed 2026, paired 95\% intervals for the WER differences favor MSMTP over both verified baselines. Using a separate lowercase, punctuation-stripped scoring protocol, the original paired comparison between MSMTP and released VocalNet gave a WER difference of $-0.19$ percentage points (95\% bootstrap CI $[-0.49,+0.10]$). This interval does not establish equivalence.

\begin{table}[t]\centering
\setlength{\tabcolsep}{4pt}
\begin{tabular}{@{}lrrr@{}}\toprule
Method & WER (\%) & GPU-hours & E2E speedup\\\midrule
MSMTP & \textbf{2.816} & \textbf{116.04} & 1.32$\times$\\
TiDAR & 3.012 & 160.61 & 1.01$\times$\\
YLKF & 3.285 & 467.35 & 0.97$\times$\\
\bottomrule\end{tabular}
\normalsize\caption{Four-epoch VocalNet-8B endpoints, training seed 2026. WER uses 2,499 OpenAudioBench questions at $K=2$. Speedup is each method's own $K=0$ latency divided by its $K=2$ latency on 64 paired questions (single request, H800), including waveform synthesis. TiDAR~\cite{liu2025tidar} and YLKF~\cite{samragh2025your} use greedy prefix-tree verification.}
\label{tab:epochs}\end{table}

\begin{table*}[!t]\centering
\small
\setlength{\tabcolsep}{4pt}
\begin{tabular}{@{}lllrrrr@{}}\toprule
Model & Dataset & Metric & FT $K=0$ & MSMTP $K=0$ & MSMTP $K=1$ & MSMTP $K=2$\\\midrule
\multirow{3}{*}{CosyVoice~2} & \multirow{3}{*}{SEED-TTS English} & WER (\%) & \textbf{2.389} & 2.414 & 2.677 & 2.643\\
 & & Naturalness & \textbf{4.90} & \textbf{4.90} & \textbf{4.90} & 4.85\\
 & & E2E speedup & 1.00$\times$ & 0.94$\times$ & 1.45$\times$ & \textbf{1.71}$\times$\\\midrule
\multirow{3}{*}{CosyVoice~2} & \multirow{3}{*}{SEED-TTS Chinese} & CER (\%) & 1.330 & 1.320 & \textbf{1.301} & 1.429\\
 & & Naturalness & 4.65 & 4.75 & 4.90 & \textbf{4.95}\\
 & & E2E speedup & 1.00$\times$ & 0.96$\times$ & 1.39$\times$ & \textbf{1.77}$\times$\\\midrule
\multirow{3}{*}{CosyVoice~3} & \multirow{3}{*}{SEED-TTS English} & WER (\%) & \textbf{1.643} & 1.787 & 2.101 & 2.872\\
 & & Naturalness & \textbf{4.80} & 4.70 & 4.60 & 4.40\\
 & & E2E speedup & 1.00$\times$ & 1.01$\times$ & 1.27$\times$ & \textbf{1.34}$\times$\\\midrule
\multirow{3}{*}{CosyVoice~3} & \multirow{3}{*}{SEED-TTS Chinese} & CER (\%) & 1.211 & \textbf{1.100} & 1.424 & 2.595\\
 & & Naturalness & \textbf{4.85} & 4.75 & 4.70 & 4.70\\
 & & E2E speedup & 1.00$\times$ & 0.91$\times$ & 1.20$\times$ & \textbf{1.45}$\times$\\\bottomrule
\end{tabular}
\normalsize\caption{Matched five-epoch CosyVoice operating points using the BF16 listening-study protocol. Full-set WER/CER are percentages (lower is better); naturalness is rated from 1 to 5 (higher is better). Single-request E2E speedup is measured on 32 stratified texts per language relative to the matched FT $K=0$ baseline on the same NVIDIA H800 GPU (higher is faster).}\label{tab:cv}
\end{table*}

These GPU-hours measure a fixed four-epoch budget. Appendix~\ref{app:seeds} reports the repeat with a second training seed.

The expanded layouts also consume the available speech context. In a one-step VocalNet-8B memory sweep at batch size one, the largest clean inputs that fit were 9,500 speech tokens for MSMTP, 4,700 for TiDAR and 1,581 for YLKF. At 200 clean tokens all three used 13.42 GB over the model-load baseline. The advantage at the memory limit comes from fitting more real speech tokens into a sequence of similar effective length.

\subsection{CosyVoice operating points}

Within each five-epoch MSMTP checkpoint (seed 1986), $K=0,1,2$ use the same weights. Table~\ref{tab:cv} reports full SEED-TTS recognition errors. Five listeners rated naturalness from 1 to 5 on 20 matched texts per model and language (320 clips). Model labels were visible. Scores average the recorded per-clip panel means.

BF16 single-request timings pair each candidate with matched FT $K=0$ on the same dedicated NVIDIA H800 GPU, alternating order over two repetitions on 32 stratified texts per language. End-to-end (E2E) timing includes text normalization, prompt feature extraction from resident audio, BF16 decoder (SDPA/CUTLASS, original repetition-aware sampling and stopping rules), FP32 vocoder, KV-cache rollback, output transfer and CPU--GPU synchronization, excluding model loading, disk I/O and ASR. At $K=2$, paired text-cluster bootstrap 95\% CIs for E2E speedup are $[1.51,1.95]\times$ (CosyVoice~2 English), $[1.61,1.94]\times$ (CosyVoice~2 Chinese), $[1.11,1.63]\times$ (CosyVoice~3 English) and $[1.25,1.69]\times$ (CosyVoice~3 Chinese); mean E2E latencies drop from $1.99/2.41/2.22/2.65$\,s (FT $K=0$, RTF $0.46/0.40/0.51/0.43$) to $1.17/1.36/1.67/1.82$\,s (RTF $0.26/0.23/0.36/0.28$, Table~\ref{tab:appendix-timing}).

Compared with FT, BF16 $K=2$ relative error increases on CosyVoice~2 are 10.6\% (English) and 7.5\% (Chinese), and on CosyVoice~3 are 74.7\% and 114.3\%. On Chinese CosyVoice~3 the substitution/deletion/insertion counts are 456/38/18 for FT and 432/25/8, 481/30/91 and 673/54/370 for MSMTP $K=0,1,2$. Insertions account for 362 of the 632 extra edits between $K=0$ and $K=2$, while naturalness changes from 4.75 to 4.70. Naturalness was rated on a subset and measures a different property from transcript fidelity. Listeners did not annotate inserted words. Table~\ref{tab:matched-edits} gives all edit counts.

\begin{figure}[t]\centering
\includegraphics[width=\columnwidth]{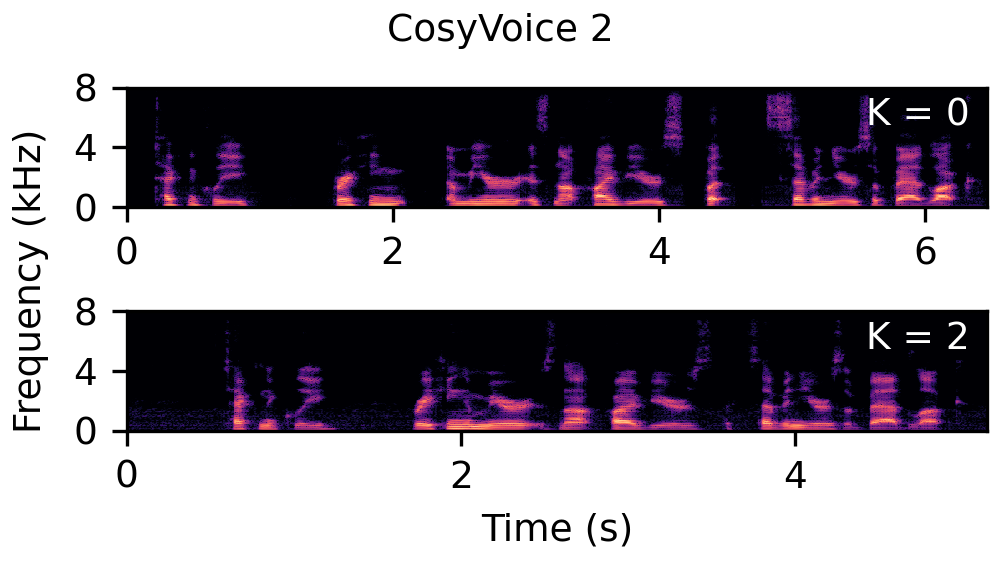}
\normalsize\caption{Matched CosyVoice~2 English outputs for the text containing ``not five years, but seven years.'' The $K=0$ ASR transcript contains ``but'' and the $K=2$ transcript omits it. The waveforms last 6.48 and 5.16 seconds. Whole-utterance spectrograms show the duration difference. The deletion is an ASR candidate without a phoneme alignment.}
\label{fig:example}\end{figure}

Figure~\ref{fig:example} illustrates a possible deletion at $K=2$. A cascaded system can combine text drafting with speech acceleration. Text drafting can change the answer, and a joint speedup must include text verification and vocoding as well as speech generation.

\subsection{Comparisons across backbones}

\begin{table*}[!t]\centering
\setlength{\tabcolsep}{4pt}
\small
\begin{tabular}{@{}llrrrrrr@{}}\toprule
\multirow{2}{*}{Model} & \multirow{2}{*}{Mode} & \multicolumn{2}{c}{SEED-TTS English} & \multicolumn{2}{c}{SEED-TTS Chinese} & \multicolumn{2}{c}{LibriTTS test-clean}\\
\cmidrule(lr){3-4}\cmidrule(lr){5-6}\cmidrule(lr){7-8}
 & & WER & SS/UT/NM & CER & SS/UT/NM & WER & SS/UT/NM\\\midrule
\multirow{5}{*}{CosyVoice~2} & FT & \textbf{2.30} & \textbf{65.6}/4.14/\textbf{3.24} & 1.40 & 74.9/3.48/3.37 & 3.15 & \textbf{64.2}/\textbf{4.40}/3.38\\
 & MSMTP $K=0$ & 2.35 & 65.5/\textbf{4.16}/\textbf{3.24} & \textbf{1.39} & \textbf{75.1}/\textbf{3.49}/\textbf{3.38} & \textbf{2.93} & 63.9/\textbf{4.40}/\textbf{3.39}\\
 & MSMTP $K=1$ & 2.66 & 65.3/4.10/3.21 & 1.85 & 75.0/3.41/3.33 & 3.34 & 63.4/4.36/3.35\\
 & MSMTP $K=2$ & 4.14 & 64.9/4.02/3.15 & 2.83 & 74.6/3.30/3.31 & 4.40 & 62.6/4.30/3.31\\
 & Head control $K=2$ & 30.78 & 55.4/3.63/3.08 & 102.1 & 68.3/2.84/3.14 & 28.46 & 50.5/3.83/3.24\\
\multirow{5}{*}{CosyVoice~3} & FT & \textbf{1.68} & 69.0/\textbf{4.00}/3.21 & \textbf{1.10} & 77.6/\textbf{3.30}/\textbf{3.36} & \textbf{3.02} & \textbf{68.8}/4.29/\textbf{3.38}\\
 & MSMTP $K=0$ & 2.13 & 69.2/3.99/\textbf{3.22} & 1.13 & \textbf{77.7}/\textbf{3.30}/\textbf{3.36} & 3.06 & \textbf{68.8}/\textbf{4.31}/\textbf{3.38}\\
 & MSMTP $K=1$ & 2.08 & 68.5/3.92/3.18 & 1.56 & 77.2/3.23/3.31 & 3.41 & 68.1/4.26/3.35\\
 & MSMTP $K=2$ & 3.46 & 67.8/3.86/3.13 & 2.22 & 76.9/3.13/3.27 & 3.81 & 67.9/4.17/3.31\\
 & Head control $K=2$ & 13.75 & 61.9/3.65/3.09 & 133.14 & 70.7/2.67/3.11 & 14.26 & 59.4/3.91/3.26\\
\multirow{5}{*}{Step-Audio~2 mini} & FT & \textbf{1.72} & 48.0/\textbf{4.20}/3.14 & 2.13 & 64.2/3.48/3.24 & \textbf{3.15} & \textbf{49.7}/\textbf{4.39}/\textbf{3.38}\\
 & MSMTP $K=0$ & 1.99 & \textbf{48.5}/\textbf{4.20}/3.13 & 2.45 & 64.4/\textbf{3.54}/3.23 & 4.38 & 49.4/4.37/3.37\\
 & MSMTP $K=1$ & 2.04 & 48.1/4.16/\textbf{3.15} & \textbf{2.11} & 64.5/3.52/\textbf{3.27} & 3.82 & 49.3/4.36/\textbf{3.38}\\
 & MSMTP $K=2$ & 2.71 & 47.8/4.10/3.10 & 2.96 & \textbf{64.9}/3.46/3.22 & 3.99 & 48.4/4.30/3.32\\
 & Head control $K=2$ & 137.0 & 24.6/1.54/2.24 & 101.3 & 33.2/1.44/2.03 & 122.0 & 23.0/1.45/2.36\\
\bottomrule\end{tabular}
\normalsize\caption{Ten-epoch TTS results. FT is autoregressive; the head control commits three tokens at $K=2$. SS/UT/NM denote SIM-O (\%), UTMOS and DNSMOS overall. One CosyVoice~3 FT English output is too short for SIM-O ($n=1{,}087$). WER/CER are percentages. See Table~\ref{tab:cv} for five-epoch results.}\label{tab:origcv}
\end{table*}

\begin{table*}[t]\centering
\small
\setlength{\tabcolsep}{5pt}
\begin{tabular}{@{}llrrrr@{}}\toprule
Model & Method & \multicolumn{2}{c}{SEED-TTS English} & \multicolumn{2}{c}{SEED-TTS Chinese}\\
\cmidrule(lr){3-4}\cmidrule(l){5-6}
\multicolumn{2}{l}{\emph{(a) Five-epoch speech adaptations (BF16 LLM)}} & WER (\%) & s/utterance & CER (\%) & s/utterance\\
\multirow{3}{*}{CosyVoice~2} & MSMTP & 2.838 & \textbf{1.43} & \textbf{1.457} & \textbf{1.54}\\
 & FlashTTS~\cite{flash} & \textbf{2.118} & 1.87 & 1.696 & 2.17\\
 & Audio-NSP~\cite{audionsp} & 5.277 & 1.65 & 4.332 & 2.31\\
\midrule
\multicolumn{2}{l}{\emph{(b) Direct vs.\ verified speech decoding (FP32)}} & WER (\%) & s/utterance & CER (\%) & s/utterance\\
\multirow{4}{*}{CosyVoice~2} & MSMTP & 2.939 & \textbf{1.15} & 1.583 & \textbf{1.30}\\
 & PARD~\cite{pard} & 2.228 & 1.68 & 1.337 & 2.48\\
 & PARD-2~\cite{pard2}, target-independent & \textbf{2.143} & 1.70 & 1.344 & 2.51\\
 & PARD-2~\cite{pard2}, target-dependent & 2.228 & 1.47 & \textbf{1.252} & 2.06\\
\bottomrule\end{tabular}
\normalsize\caption{CosyVoice~2 speech adaptations at nominal width three (MSMTP $K=2$), seed 1986. Error rates use the full test sets. Latency is mean single-request time to a waveform on H800, with 32 texts per language timed twice per method. Lower values are better throughout.}\label{tab:competitors}
\end{table*}

Table~\ref{tab:competitors}(a) uses a separate five-epoch run on 550.6 hours of filtered LibriTTS. MSMTP has the lowest latency in both languages and the lowest Chinese CER. FlashTTS leads on English WER; its verifier recomputes the full prefix. Audio-NSP uses fixed width. In Table~\ref{tab:competitors}(b), MSMTP emits speech tokens directly with its native head. PARD and PARD-2 use a separate six-layer drafter and a frozen five-epoch target that verifies its proposals. Drafters train for one warm-up epoch and five adaptation epochs. At nominal width three, verification with repetition-aware sampling can emit a correction or bonus token. Across CosyVoice~2 and CosyVoice~3 in English and Chinese, MSMTP had lower end-to-end latency and the verified PARD variants had lower recognition error. Tables~\ref{tab:early-competitors} and~\ref{tab:pard-cv3} report the one-epoch controls and CosyVoice~3 verification results, respectively.

\paragraph{Spoken answer quality.} On GLM-4-Voice we re-scored ASR transcripts of spoken answers from two-epoch runs using DeepSeek-V4.1-Flash-1017. FT $K=0$ and MSMTP $K=2$ scored 59.27/63.73\% on Llama Questions (300 questions), 46.30/45.30\% on TriviaQA (1,000) and 48.70/46.00\% on WebQuestions (1,000). For WebQuestions the paired 95\% CI for the $-2.70$ percentage-point difference is $[-5.20,-0.20]$. The other two intervals cross zero.

The full-acceptance head control has higher $K=2$ error than MSMTP throughout Table~\ref{tab:origcv}. Verified Medusa adds an acceptance step. On SEED-TTS English, CosyVoice~2 FT and MSMTP $K=2$ have real-time factors of 1.06 and 0.65, respectively, and WER of 2.30\% and 4.14\%. 

\paragraph{Error types and prosody.}
For ten-epoch CosyVoice~3 on SEED-TTS English (Table~\ref{tab:origcv}), substitutions per 100 reference words rise from 1.55 at $K=0$ to 2.26 at $K=2$. Deletions rise from 0.50 to 0.97 and insertions from 0.08 to 0.23. On 300 paired texts, speaking rate rises by 0.12 words/s (95\% CI $[0.06,0.18]$). Pitch variability changes by $-0.04$ semitones (95\% CI $[-0.18,0.10]$).

\begin{table}[!t]\centering
\small
\setlength{\tabcolsep}{3pt}
\begin{tabular}{@{}llrr@{}}\toprule
Change & Setting & WER $\downarrow$ & UTMOS $\uparrow$\\\midrule
Reference & MSMTP & \textbf{3.22} & \textbf{4.49}\\\midrule
Training heads & Shared native head & 4.73 & 4.48\\
\cmidrule(lr){1-4}
\multirow{2}{*}{\makecell[l]{Infer with native\\and auxiliary heads}} & Random init. & 5.10 & 4.47\\
 & Init.\ from native & 5.90 & 4.47\\
\cmidrule(lr){1-4}
\multirow{2}{*}{\makecell[l]{Infer with one\\auxiliary head}} & Head 1 & 4.56 & 4.48\\
 & Head 2 & 4.60 & 4.48\\
\cmidrule(lr){1-4}
Block attention & Causal & 3.64 & \textbf{4.49}\\
\bottomrule\end{tabular}
\normalsize\caption{VocalNet-8B on OpenAudioBench at $K=2$ (WER in \%). The reference trains split heads with random auxiliary initialization, uses the native head at inference and attends bidirectionally within each mask block. Other rows change the indicated settings. Generation across blocks remains autoregressive.}\label{tab:main-heads}
\end{table}

\subsection{Measured decoder latency}

At $K=2$, committed tokens per forward are 3.00 on VocalNet-1B/8B, 2.99 on CosyVoice~2 and CosyVoice~3 and 2.94 on Step-Audio~2 mini and GLM-4-Voice. On H800, talker-only speedups over the same decoding path at $K=0$ are $1.91/1.93\times$, $2.39/1.95\times$, $2.43\times$ and $2.57\times$, respectively. These fixed-length decoder probes exclude waveform synthesis. The VocalNet probe instantiates the talker without trained weights, disables EOS and measures 15 tokens. The other backbones use a 200-token window. End-to-end timings use the matched baselines in Tables~\ref{tab:epochs} and~\ref{tab:cv}.

On a single NVIDIA L20X, the released VocalNet-8B talker took 900.81 ms for 500 tokens, including 308.94 ms in its MTP layers. MSMTP took 741.06 ms, including 31.89 ms for rollback (100 runs). For 2,000 tokens the totals were 5,079.03 and 4,069.94 ms. Nominal tokens per forward do not measure either elapsed time or waveform latency.

\subsection{Mechanistic Analysis}\label{sec:mechanistic}

\paragraph{Text conditioning.}
We analyze the final speech-decoder layer on 200 held-out VocalNet-8B utterances. Cross-modal attention measures the fraction of attention mass assigned to text hidden states rather than acoustic history. MSMTP's ratio is $0.1072$, compared with $0.0912$ for the released model, $0.0856$ for the TiDAR layout and $0.0845$ for the YLKF layout. The paired difference from the released model has a 95\% bootstrap interval of $[0.014,0.018]$; the Wilcoxon signed-rank test gives $p<10^{-30}$. These evaluate different quantities: the interval describes the paired mean difference, while the test evaluates paired ranks.

The mean argmax probability is $0.3226$ for MSMTP, $0.3944$ for the TiDAR layout and $0.3778$ for the YLKF layout. Increased text attention and lower acoustic confidence are consistent with less reliance on local acoustic repetition, but these observational measurements alone do not establish robustness.

\paragraph{Corrupted acoustic histories.}
We therefore teacher-force the layout controls on 60 held-out utterances, replacing a fraction $r$ of preceding speech tokens with random vocabulary IDs. All models use the same decoder architecture and native-head inference. At clean target positions, MSMTP's next-token cross-entropy rises from $2.588$ at $r=0$ to $4.472$ at $r=0.5$. The TiDAR and YLKF layouts rise from $2.466$ to $5.146$ and from $2.480$ to $5.113$, respectively. MSMTP retains 53\% of its clean next-token accuracy at this corruption level, versus 43\% for both expanded layouts. Thus, although its clean-history loss is higher, its increase under corruption is smaller. A paired bootstrap test of the loss increase gives $p<10^{-4}$ against each layout. This controlled intervention supports the benefit of training on damaged histories; it does not guarantee unchanged quality during free-running decoding.

\subsection{Ablation Study}\label{sec:ablation}

\paragraph{Training heads and inference routing.}
Table~\ref{tab:main-heads} separates the projections used for training from those used to commit speech tokens. With bidirectional block attention, split-head training and native-head inference give the lowest WER (3.22\%). Sharing the head during training raises WER to 4.73\%. With split training, retaining any auxiliary head at inference also raises WER, while UTMOS varies by only 0.02.

The effect depends on the backbone: Table~\ref{tab:cv} uses split training heads for CosyVoice~2, but shared training heads for CosyVoice~3. Both decode through the native head. The VocalNet result therefore motivates head-routing ablations rather than a universal choice of training heads.

\paragraph{Layout mismatch versus head mismatch.}
Training places mask blocks inside the history, whereas inference appends them after the committed prefix. On 4,435 held-out mask positions, hidden-state cosine similarity between the two layouts is $0.985$ (95\% interval $[0.984,0.986]$). Logit KL divergence between layouts is $0.093$ under the native head and $0.075$ under the auxiliary head; applying different heads under the same layout gives a larger divergence of $0.294$. This supports distinguishing a change of output projection from a change of mask placement.

\paragraph{Masking and attention.}
With causal versus bidirectional intra-block attention, WER is 3.64 versus 3.22\%. At 10/20/30/40/50/60\% masking, WER is 3.61/3.35/3.22/3.36/3.40/3.40\%. Training $N=3,5,7$ gives 3.36/3.22/3.55\% at the same $K=2$. The auxiliary-loss coefficient also has an interior optimum in this grid: $1.0/0.1/0.01$ gives 3.91/3.22/3.41\% WER. The one-factor sweeps favor 30\% masking, $N=5$ and coefficient 0.1.

At $K=4$, the $N=5$ model gives 3.94\% WER; at $K=6$, the $N=7$ model gives 5.83\%. More trained mask positions therefore do not imply that the largest inference horizon is preferable. We select $K$ using recognition error and measured latency together.

\FloatBarrier
\section{Conclusion}

MSMTP's in-place mask replacement preserves the training sequence length and routes inference through the native next-token head. It reduces per-step cost in the expanded-layout controls and total GPU-hours in the four-epoch VocalNet comparison. The useful inference horizon depends on the backbone, language and application. In particular, fast direct decoding can increase insertions even when speech still sounds natural.

\FloatBarrier
\begingroup
\small
\bibliography{references}

\begin{thebibliography}{55}
\providecommand{\natexlab}[1]{#1}

\bibitem[{An et~al.(2026{\natexlab{a}})An, Bai, Liu, Li, and Barsoum}]{pard}
An, Z.; Bai, H.; Liu, Z.; Li, D.; and Barsoum, E. 2026{\natexlab{a}}.
\newblock {PARD: Accelerating LLM Inference with Low-Cost PARallel Draft Model
  Adaptation}.
\newblock In \emph{International Conference on Learning Representations}.

\bibitem[{An et~al.(2026{\natexlab{b}})An, Liu, Liu, Li, Liu, and
  Barsoum}]{pard2}
An, Z.; Liu, T.; Liu, Z.; Li, D.; Liu, R.; and Barsoum, E. 2026{\natexlab{b}}.
\newblock {PARD-2: Target-Aligned Parallel Draft Model for Dual-Mode
  Speculative Decoding}.
\newblock \emph{arXiv:2605.08632}.

\bibitem[{Anastassiou et~al.(2024)Anastassiou, Chen, Chen, Chen, Chen, Chen,
  Cong, Deng, Ding, Gao, Gong, Huang, Huang, Huang, Huo, Jia, Li, Li, Li, Li,
  Li, Li, Liu, Liu, Liu, Liu, Liu, Liu, Lu, Pan, Wang, Wang, Wang, Wei, Wu,
  Yao, Yang, Yi, Zhang, Zhang, Zhang, Zhang, Zhang, Zhao, Zhong, and
  Zhuang}]{anastassiou2024seedttsfamilyhighqualityversatile}
Anastassiou, P.; Chen, J.; Chen, J.; Chen, Y.; Chen, Z.; Chen, Z.; Cong, J.;
  Deng, L.; Ding, C.; Gao, L.; Gong, M.; Huang, P.; Huang, Q.; Huang, Z.; Huo,
  Y.; Jia, D.; Li, C.; Li, F.; Li, H.; Li, J.; Li, X.; Li, X.; Liu, L.; Liu,
  S.; Liu, S.; Liu, X.; Liu, Y.; Liu, Z.; Lu, L.; Pan, J.; Wang, X.; Wang, Y.;
  Wang, Y.; Wei, Z.; Wu, J.; Yao, C.; Yang, Y.; Yi, Y.; Zhang, J.; Zhang, Q.;
  Zhang, S.; Zhang, W.; Zhang, Y.; Zhao, Z.; Zhong, D.; and Zhuang, X. 2024.
\newblock Seed-TTS: A Family of High-Quality Versatile Speech Generation
  Models.
\newblock arXiv:2406.02430.

\bibitem[{Cai et~al.(2024)Cai, Li, Geng, Peng, Lee, Chen, and
  Dao}]{cai2024medusa}
Cai, T.; Li, Y.; Geng, Z.; Peng, H.; Lee, J.~D.; Chen, D.; and Dao, T. 2024.
\newblock Medusa: Simple {LLM} Inference Acceleration Framework with Multiple
  Decoding Heads.
\newblock In Salakhutdinov, R.; Kolter, Z.; Heller, K.; Weller, A.; Oliver, N.;
  Scarlett, J.; and Berkenkamp, F., eds., \emph{Proceedings of the 41st
  International Conference on Machine Learning}, volume 235 of
  \emph{Proceedings of Machine Learning Research}, 5209--5235. Vienna, Austria:
  PMLR.

\bibitem[{Cao et~al.(2026)Cao, Cheng, Fu, Wu, You, Wu, and Hu}]{audionsp}
Cao, L.; Cheng, X.; Fu, D.; Wu, W.; You, F.; Wu, Z.; and Hu, H. 2026.
\newblock {Audio-NSP: Data-Centric Semi-Autoregressive Generation for Large
  Audio-Language Models}.
\newblock In \emph{Interspeech}, 4088--4093.

\bibitem[{Chen et~al.(2022)Chen, Wang, Chen, Wu, Liu, Chen, Li, Kanda,
  Yoshioka, Xiao, Wu, Zhou, Ren, Qian, Qian, Wu, Zeng, Yu, and
  Wei}]{chen2022wavlm}
Chen, S.; Wang, C.; Chen, Z.; Wu, Y.; Liu, S.; Chen, Z.; Li, J.; Kanda, N.;
  Yoshioka, T.; Xiao, X.; Wu, J.; Zhou, L.; Ren, S.; Qian, Y.; Qian, Y.; Wu,
  J.; Zeng, M.; Yu, X.; and Wei, F. 2022.
\newblock WavLM: Large-Scale Self-Supervised Pre-Training for Full Stack Speech
  Processing.
\newblock \emph{IEEE Journal of Selected Topics in Signal Processing}, 16(6):
  1505--1518.

\bibitem[{Chen et~al.(2025)Chen, Ma, Yan, Liang, Li, Xu, Niu, Zhu, Yang, Liu,
  Yu, Hu, Li, Lu, Liu, and Chen}]{chen2025slam}
Chen, W.; Ma, Z.; Yan, R.; Liang, Y.; Li, X.; Xu, R.; Niu, Z.; Zhu, Y.; Yang,
  Y.; Liu, Z.; Yu, K.; Hu, Y.; Li, J.; Lu, Y.; Liu, S.; and Chen, X. 2025.
\newblock {SLAM}-Omni: Timbre-Controllable Voice Interaction System with
  Single-Stage Training.
\newblock In Che, W.; Nabende, J.; Shutova, E.; and Pilehvar, M.~T., eds.,
  \emph{Findings of the Association for Computational Linguistics: ACL 2025},
  2262--2282. Vienna, Austria: Association for Computational Linguistics.
\newblock ISBN 979-8-89176-256-5.

\bibitem[{Chen et~al.(2023)Chen, Zheng, Wang, Cheng, Chen, and
  Qi}]{chen23o_interspeech}
Chen, Y.; Zheng, S.; Wang, H.; Cheng, L.; Chen, Q.; and Qi, J. 2023.
\newblock {An Enhanced Res2Net with Local and Global Feature Fusion for Speaker
  Verification}.
\newblock In \emph{{Interspeech 2023}}, 2228--2232.

\bibitem[{Cheng et~al.(2026)Cheng, Wang, Liu, Wu, Gu, Wang, and
  Wang}]{cheng2026vocalnetmdm}
Cheng, Z.; Wang, Y.; Liu, H.; Wu, R.; Gu, Q.; Wang, Y.; and Wang, Y. 2026.
\newblock VocalNet-MDM: Accelerating Streaming Speech LLM via Self-Distilled
  Masked Diffusion Modeling.
\newblock arXiv preprint arXiv:2602.08607.

\bibitem[{Cui et~al.(2025)Cui, Yu, Jiao, Meng, Zhang, Wang, Guo, and
  King}]{cui2025recent}
Cui, W.; Yu, D.; Jiao, X.; Meng, Z.; Zhang, G.; Wang, Q.; Guo, S.~Y.; and King,
  I. 2025.
\newblock Recent advances in speech language models: A survey.
\newblock In \emph{Proceedings of the 63rd Annual Meeting of the Association
  for Computational Linguistics (Volume 1: Long Papers)}, 13943--13970.

\bibitem[{Du et~al.(2024{\natexlab{a}})Du, Guo, Shen, Liu, Liang, Chen, Wang,
  Zhang, and Yu}]{du2024unicats}
Du, C.; Guo, Y.; Shen, F.; Liu, Z.; Liang, Z.; Chen, X.; Wang, S.; Zhang, H.;
  and Yu, K. 2024{\natexlab{a}}.
\newblock Unicats: A unified context-aware text-to-speech framework with
  contextual vq-diffusion and vocoding.
\newblock In \emph{Proceedings of the AAAI Conference on Artificial
  Intelligence}, volume~38, 17924--17932.

\bibitem[{Du et~al.(2025)Du, Gao, Wang, Yu, Zhao, Wang, Lv, Wang, Ni, Shi, An,
  Yang, Li, Chen, Gao, Chen, Gu, Chen, Chen, Zhang, Wang, and
  Ye}]{du2025cosyvoice3}
Du, Z.; Gao, C.; Wang, Y.; Yu, F.; Zhao, T.; Wang, H.; Lv, X.; Wang, H.; Ni,
  C.; Shi, X.; An, K.; Yang, G.; Li, Y.; Chen, Y.; Gao, Z.; Chen, Q.; Gu, Y.;
  Chen, M.; Chen, Y.; Zhang, S.; Wang, W.; and Ye, J. 2025.
\newblock CosyVoice 3: Towards In-the-wild Speech Generation via Scaling-up and
  Post-training.
\newblock \emph{arXiv preprint arXiv:2505.17589}.

\bibitem[{Du et~al.(2024{\natexlab{b}})Du, Wang, Chen, Shi, Lv, Zhao, Gao,
  Yang, Gao, Wang et~al.}]{du2024cosyvoice}
Du, Z.; Wang, Y.; Chen, Q.; Shi, X.; Lv, X.; Zhao, T.; Gao, Z.; Yang, Y.; Gao,
  C.; Wang, H.; et~al. 2024{\natexlab{b}}.
\newblock Cosyvoice 2: Scalable streaming speech synthesis with large language
  models.
\newblock \emph{arXiv preprint arXiv:2412.10117}.

\bibitem[{Gao et~al.(2022)Gao, Zhang, McLoughlin, and Yan}]{gao2022paraformer}
Gao, Z.; Zhang, S.; McLoughlin, I.; and Yan, Z. 2022.
\newblock Paraformer: Fast and Accurate Parallel Transformer for
  Non-autoregressive End-to-End Speech Recognition.
\newblock In \emph{Proc. Interspeech 2022}, 2063--2067.

\bibitem[{Gat et~al.(2025)Gat, Ben-Hamu, Havasi, Haziza, Reizenstein, Synnaeve,
  Lopez-Paz, Karrer, and Lipman}]{gat2025set}
Gat, I.; Ben-Hamu, H.; Havasi, M.; Haziza, D.; Reizenstein, J.; Synnaeve, G.;
  Lopez-Paz, D.; Karrer, B.; and Lipman, Y. 2025.
\newblock Set block decoding is a language model inference accelerator.
\newblock \emph{arXiv preprint arXiv:2509.04185}.

\bibitem[{Gerontopoulos, Gidaris, and Komodakis(2025)}]{mutor}
Gerontopoulos, A.; Gidaris, S.; and Komodakis, N. 2025.
\newblock {Multi-Token Prediction Needs Registers}.
\newblock In \emph{Advances in Neural Information Processing Systems}.

\bibitem[{Gloeckle et~al.(2024)Gloeckle, Idrissi, Rozi{\`e}re, Lopez-Paz, and
  Synnaeve}]{gloeckle2024better}
Gloeckle, F.; Idrissi, B.~Y.; Rozi{\`e}re, B.; Lopez-Paz, D.; and Synnaeve, G.
  2024.
\newblock Better \& faster large language models via multi-token prediction.
\newblock \emph{arXiv preprint arXiv:2404.19737}.

\bibitem[{Ji et~al.(2024)Ji, Chen, Fang, Zuo, Lu, Wang, Jiang, Zhou, Liu, Cheng
  et~al.}]{ji2024wavchat}
Ji, S.; Chen, Y.; Fang, M.; Zuo, J.; Lu, J.; Wang, H.; Jiang, Z.; Zhou, L.;
  Liu, S.; Cheng, X.; et~al. 2024.
\newblock Wavchat: A survey of spoken dialogue models.
\newblock \emph{arXiv preprint arXiv:2411.13577}.

\bibitem[{Li et~al.(2025{\natexlab{a}})Li, Li, Wang, Zhang, Guo, Wang, Chen,
  and Yu}]{li2025robust}
Li, B.; Li, Z.; Wang, H.; Zhang, H.; Guo, Y.; Wang, H.; Chen, X.; and Yu, K.
  2025{\natexlab{a}}.
\newblock Robust and Efficient Autoregressive Speech Synthesis with Dynamic
  Chunk-wise Prediction Policy.
\newblock \emph{arXiv preprint arXiv:2506.22023}.

\bibitem[{Li et~al.(2025{\natexlab{b}})Li, Wang, Zhang, Guo, and
  Yu}]{li2025fast}
Li, B.; Wang, H.; Zhang, S.; Guo, Y.; and Yu, K. 2025{\natexlab{b}}.
\newblock Fast and high-quality auto-regressive speech synthesis via
  speculative decoding.
\newblock In \emph{ICASSP 2025-2025 IEEE International Conference on Acoustics,
  Speech and Signal Processing (ICASSP)}, 1--5. IEEE.

\bibitem[{Li et~al.(2025{\natexlab{c}})Li, Liu, Zhang, Chen, Li, Li, Liu, Ming,
  Dong, Pan et~al.}]{li2025baichuan}
Li, Y.; Liu, J.; Zhang, T.; Chen, S.; Li, T.; Li, Z.; Liu, L.; Ming, L.; Dong,
  G.; Pan, D.; et~al. 2025{\natexlab{c}}.
\newblock Baichuan-omni-1.5 technical report.
\newblock \emph{arXiv preprint arXiv:2501.15368}.

\bibitem[{Li et~al.(2024{\natexlab{a}})Li, Wei, Zhang, and
  Zhang}]{li2024eagle1}
Li, Y.; Wei, F.; Zhang, C.; and Zhang, H. 2024{\natexlab{a}}.
\newblock EAGLE: speculative sampling requires rethinking feature uncertainty.
\newblock In \emph{Proceedings of the 41st International Conference on Machine
  Learning}, 28935--28948.

\bibitem[{Li et~al.(2025{\natexlab{d}})Li, Wei, Zhang, and Zhang}]{li2025eagle}
Li, Y.; Wei, F.; Zhang, C.; and Zhang, H. 2025{\natexlab{d}}.
\newblock {EAGLE}-3: Scaling up Inference Acceleration of Large Language Models
  via Training-Time Test.
\newblock In \emph{The Thirty-ninth Annual Conference on Neural Information
  Processing Systems}.

\bibitem[{Li et~al.(2026)Li, Xu, Jin, Wang, Meng, Wang, Chen, Cui, Hu, Geng,
  Deng, and Liu}]{li2026multiprecision}
Li, Z.; Xu, H.; Jin, Z.; Wang, T.; Meng, L.; Wang, H.; Chen, Y.; Cui, M.; Hu,
  S.; Geng, M.; Deng, J.; and Liu, X. 2026.
\newblock {Toward Extremely Low-Bit and Multi-Precision Conformer and Speech
  Foundation Model Quantization}.
\newblock \emph{IEEE Transactions on Audio, Speech and Language Processing},
  34: 4331--4347.

\bibitem[{Li et~al.(2024{\natexlab{b}})Li, Xu, Wang, Hu, Jin, Hu, Deng, Cui,
  Geng, and Liu}]{li24o_interspeech}
Li, Z.; Xu, H.; Wang, T.; Hu, S.; Jin, Z.; Hu, S.; Deng, J.; Cui, M.; Geng, M.;
  and Liu, X. 2024{\natexlab{b}}.
\newblock {One-pass Multiple Conformer and Foundation Speech Systems
  Compression and Quantization Using An All-in-one Neural Model}.
\newblock In \emph{Interspeech 2024}, 4503--4507.

\bibitem[{Lin et~al.(2025)Lin, Zhang, Yuan, Yan, Liu, Wu, Hu, and
  Yu}]{lin25h_interspeech}
Lin, Z.; Zhang, Y.; Yuan, Y.; Yan, Y.; Liu, J.; Wu, Z.; Hu, P.; and Yu, Q.
  2025.
\newblock {Accelerating Autoregressive Speech Synthesis Inference With Speech
  Speculative Decoding}.
\newblock In \emph{{Interspeech 2025}}, 5533--5537.

\bibitem[{Liu et~al.(2024)Liu, Feng, Xue, Wang, Wu, Lu, Zhao, Deng, Zhang, Ruan
  et~al.}]{liu2024deepseek}
Liu, A.; Feng, B.; Xue, B.; Wang, B.; Wu, B.; Lu, C.; Zhao, C.; Deng, C.;
  Zhang, C.; Ruan, C.; et~al. 2024.
\newblock Deepseek-v3 technical report.
\newblock \emph{arXiv preprint arXiv:2412.19437}.

\bibitem[{Liu et~al.(2025{\natexlab{a}})Liu, He, Zeng, Zhang, Zhang, Wu, Jia,
  Liu, Zhou, and Zhou}]{liu2025wedlm}
Liu, A.; He, M.; Zeng, S.; Zhang, S.; Zhang, L.; Wu, C.; Jia, W.; Liu, Y.;
  Zhou, X.; and Zhou, J. 2025{\natexlab{a}}.
\newblock Wedlm: Reconciling diffusion language models with standard causal
  attention for fast inference.
\newblock \emph{arXiv preprint arXiv:2512.22737}.

\bibitem[{Liu et~al.(2025{\natexlab{b}})Liu, Dong, Ye, Mehta, Fu, Singh, Kautz,
  Zhang, and Molchanov}]{liu2025tidar}
Liu, J.; Dong, X.; Ye, Z.; Mehta, R.; Fu, Y.; Singh, V.; Kautz, J.; Zhang, C.;
  and Molchanov, P. 2025{\natexlab{b}}.
\newblock Tidar: Think in diffusion, talk in autoregression.
\newblock \emph{arXiv preprint arXiv:2511.08923}.

\bibitem[{Liu et~al.(2025{\natexlab{c}})Liu, Guo, Xu, Lv, Chu, Liu, and
  Lin}]{liu-etal-2025-analyzing}
Liu, W.; Guo, Z.; Xu, J.; Lv, Y.; Chu, Y.; Liu, Z.; and Lin, J.
  2025{\natexlab{c}}.
\newblock Analyzing and Mitigating Inconsistency in Discrete Speech Tokens for
  Neural Codec Language Models.
\newblock In Che, W.; Nabende, J.; Shutova, E.; and Pilehvar, M.~T., eds.,
  \emph{Proceedings of the 63rd Annual Meeting of the Association for
  Computational Linguistics (Volume 1: Long Papers)}, 31035--31046. Vienna,
  Austria: Association for Computational Linguistics.
\newblock ISBN 979-8-89176-251-0.

\bibitem[{Nguyen et~al.(2025)Nguyen, Kim, Choi, Choi, Park, Lee, and
  Chung}]{nguyen2025accelerating}
Nguyen, T.~D.; Kim, J.-H.; Choi, J.; Choi, S.; Park, J.; Lee, Y.; and Chung,
  J.~S. 2025.
\newblock Accelerating codec-based speech synthesis with multi-token prediction
  and speculative decoding.
\newblock In \emph{ICASSP 2025-2025 IEEE International Conference on Acoustics,
  Speech and Signal Processing (ICASSP)}, 1--5. IEEE.

\bibitem[{Radford et~al.(2023)Radford, Kim, Xu, Brockman, McLeavey, and
  Sutskever}]{radford2023robust}
Radford, A.; Kim, J.~W.; Xu, T.; Brockman, G.; McLeavey, C.; and Sutskever, I.
  2023.
\newblock Robust speech recognition via large-scale weak supervision.
\newblock In \emph{International conference on machine learning}, 28492--28518.
  PMLR.

\bibitem[{Reddy, Gopal, and Cutler(2022)}]{reddy2022dnsmos}
Reddy, C.~K.; Gopal, V.; and Cutler, R. 2022.
\newblock DNSMOS P. 835: A non-intrusive perceptual objective speech quality
  metric to evaluate noise suppressors.
\newblock In \emph{ICASSP 2022-2022 IEEE international conference on acoustics,
  speech and signal processing (ICASSP)}, 886--890. IEEE.

\bibitem[{Saeki et~al.(2022)Saeki, Xin, Nakata, Koriyama, Takamichi, and
  Saruwatari}]{saeki2022utmos}
Saeki, T.; Xin, D.; Nakata, W.; Koriyama, T.; Takamichi, S.; and Saruwatari, H.
  2022.
\newblock UTMOS: UTokyo-SaruLab System for VoiceMOS Challenge 2022.
\newblock In \emph{Proc. Interspeech 2022}, 4521--4525.

\bibitem[{Samragh et~al.(2025)Samragh, Kundu, Harrison, Nishu, Naik, Cho, and
  Farajtabar}]{samragh2025your}
Samragh, M.; Kundu, A.; Harrison, D.; Nishu, K.; Naik, D.; Cho, M.; and
  Farajtabar, M. 2025.
\newblock Your llm knows the future: Uncovering its multi-token prediction
  potential.
\newblock \emph{arXiv preprint arXiv:2507.11851}.

\bibitem[{Segal-Feldman et~al.(2025)Segal-Feldman, Shamsian, Navon, Hetz, and
  Keshet}]{segal2025whisper}
Segal-Feldman, Y.; Shamsian, A.; Navon, A.; Hetz, G.; and Keshet, J. 2025.
\newblock Whisper in medusa’s ear: Multi-head efficient decoding for
  transformer-based asr.
\newblock In \emph{ICASSP 2025-2025 IEEE International Conference on Acoustics,
  Speech and Signal Processing (ICASSP)}, 1--5. IEEE.

\bibitem[{Shi et~al.(2026)Shi, Zhou, Lin, Cui, Zeng, Zhou, Wang, Liu, Luo, Wang
  et~al.}]{shi2026ultraeval}
Shi, Q.; Zhou, J.; Lin, B.; Cui, J.; Zeng, G.; Zhou, Y.; Wang, Z.; Liu, X.;
  Luo, Z.; Wang, Y.; et~al. 2026.
\newblock UltraEval-Audio: A Unified Framework for Comprehensive Evaluation of
  Audio Foundation Models.
\newblock \emph{arXiv preprint arXiv:2601.01373}.

\bibitem[{Tian et~al.(2025)Tian, Zhu, Xie, Ye, Xue, and Xie}]{tian2025llasa+}
Tian, W.; Zhu, X.; Xie, H.; Ye, Z.; Xue, W.; and Xie, L. 2025.
\newblock Llasa+: Free Lunch for Accelerated and Streaming Llama-Based Speech
  Synthesis.
\newblock \emph{arXiv preprint arXiv:2508.06262}.

\bibitem[{Wang et~al.(2026)Wang, Jin, Tang, Li, Li, Chen, Hu, Yu, Li, Zhuang
  et~al.}]{wang2026towards}
Wang, S.; Jin, Z.; Tang, C.; Li, Q.; Li, B.; Chen, C.; Hu, Y.; Yu, W.; Li, Y.;
  Zhuang, J.; et~al. 2026.
\newblock Towards general auditory intelligence for machine listening and
  speaking.
\newblock \emph{Nature Machine Intelligence}, 8(8): 1201--1220.

\bibitem[{Wang et~al.(2025{\natexlab{a}})Wang, Xie, Jin, Geng, Deng, Li, Hu,
  Hu, Li, Cui et~al.}]{wang2025towards}
Wang, T.; Xie, X.; Jin, Z.; Geng, M.; Deng, J.; Li, Z.; Hu, S.; Hu, S.; Li, G.;
  Cui, M.; et~al. 2025{\natexlab{a}}.
\newblock Towards Effective and Efficient Non-autoregressive decoders for
  Conformer and LLM-based ASR using Block-based Attention Mask.
\newblock \emph{IEEE Transactions on Audio, Speech and Language Processing},
  33: 4880--4896.

\bibitem[{Wang et~al.(2024)Wang, Xie, Li, Hu, Jin, Deng, Cui, Hu, Geng, Li
  et~al.}]{wang2024towards}
Wang, T.; Xie, X.; Li, Z.; Hu, S.; Jin, Z.; Deng, J.; Cui, M.; Hu, S.; Geng,
  M.; Li, G.; et~al. 2024.
\newblock Towards Effective and Efficient Non-autoregressive Decoding Using
  Block-based Attention Mask.
\newblock In \emph{Proc. Interspeech 2024}, 262--266.

\bibitem[{Wang et~al.(2025{\natexlab{b}})Wang, Cheng, Liu, Wu, Gu, Wang, and
  Wang}]{wang2025vocalnetm2}
Wang, Y.; Cheng, Z.; Liu, H.; Wu, R.; Gu, Q.; Wang, Y.; and Wang, Y.
  2025{\natexlab{b}}.
\newblock VocalNet-M2: Advancing Low-Latency Spoken Language Modeling via
  Integrated Multi-Codebook Tokenization and Multi-Token Prediction.
\newblock \emph{arXiv preprint arXiv:2511.10232}.

\bibitem[{Wang et~al.(2025{\natexlab{c}})Wang, Liu, Cheng, Wu, Gu, Wang, and
  Wang}]{wang2025vocalnet}
Wang, Y.; Liu, H.; Cheng, Z.; Wu, R.; Gu, Q.; Wang, Y.; and Wang, Y.
  2025{\natexlab{c}}.
\newblock {V}ocal{N}et: Speech {LLM}s with Multi-Token Prediction for Faster
  and High-Quality Generation.
\newblock In Christodoulopoulos, C.; Chakraborty, T.; Rose, C.; and Peng, V.,
  eds., \emph{Proceedings of the 2025 Conference on Empirical Methods in
  Natural Language Processing}, 19584--19601. Suzhou, China: Association for
  Computational Linguistics.
\newblock ISBN 979-8-89176-332-6.

\bibitem[{Wang et~al.(2025{\natexlab{d}})Wang, Zhan, Liu, Zeng, Guo, Zheng,
  Zhang, Zhang, Zhang, and Wu}]{maskgct}
Wang, Y.; Zhan, H.; Liu, L.; Zeng, R.; Guo, H.; Zheng, J.; Zhang, Q.; Zhang,
  S.; Zhang, X.; and Wu, Z. 2025{\natexlab{d}}.
\newblock {MaskGCT: Zero-Shot Text-to-Speech with Masked Generative Codec
  Transformer}.
\newblock In \emph{International Conference on Learning Representations}.

\bibitem[{Wei et~al.(2025)Wei, Zhong, Xu, Wang, Huang, and Li}]{wei2025specasr}
Wei, L.; Zhong, S.; Xu, S.; Wang, R.; Huang, R.; and Li, M. 2025.
\newblock SpecASR: Accelerating LLM-based Automatic Speech Recognition via
  Speculative Decoding.
\newblock In \emph{2025 62nd ACM/IEEE Design Automation Conference (DAC)},
  1--7. IEEE.

\bibitem[{Wu et~al.(2025)Wu, Yan, Hu, Yi, Feng, Tian, Shen, Yu, Zhang, Li,
  Chen, Liu, You, Zhang, Li, Yang, Deng, Huang, Li, Zhang, You
  et~al.}]{wu2025stepaudio2}
Wu, B.; Yan, C.; Hu, C.; Yi, C.; Feng, C.; Tian, F.; Shen, F.; Yu, G.; Zhang,
  H.; Li, J.; Chen, M.; Liu, P.; You, W.; Zhang, X.; Li, X.; Yang, X.; Deng,
  Y.; Huang, Y.; Li, Y.; Zhang, Y.; You, Z.; et~al. 2025.
\newblock Step-Audio 2 Technical Report.
\newblock \emph{arXiv preprint arXiv:2507.16632}.

\bibitem[{Xie et~al.(2026)Xie, Ren, Guo, You, Li, Hu, Ma, Chen, Xu, Huang, Tan,
  Wang, and Xie}]{flash}
Xie, H.; Ren, X.; Guo, D.; You, R.; Li, W.; Hu, J.; Ma, G.; Chen, H.; Xu, K.;
  Huang, R.; Tan, W.; Wang, X.; and Xie, L. 2026.
\newblock {FlashTTS: Fast Streaming TTS with MTP Acceleration and X-pred Mean
  Flow Distillation}.
\newblock In \emph{Interspeech}, 4726--4730.

\bibitem[{Xie and Wu(2024)}]{xie2024mini}
Xie, Z.; and Wu, C. 2024.
\newblock Mini-omni: Language models can hear, talk while thinking in
  streaming.
\newblock \emph{arXiv preprint arXiv:2408.16725}.

\bibitem[{Xu et~al.(2026{\natexlab{a}})Xu, Li, Chen, Wang, Jin, Li, Deng, Deng,
  Wang, Hu, Cui, Geng, and Liu}]{xu2026highperformancefinegrainedsslspeech}
Xu, H.; Li, Z.; Chen, Y.; Wang, H.; Jin, Z.; Li, G.; Deng, J.; Deng, C.; Wang,
  T.; Hu, S.; Cui, M.; Geng, M.; and Liu, X. 2026{\natexlab{a}}.
\newblock {Towards High-performance and Fine-grained SSL Speech Foundation
  Models Pruning Using Sparsity-Aware Self-Pinching Gates}.
\newblock arXiv:2611.38714.

\bibitem[{Xu et~al.(2025)Xu, Li, Chen, Wang, Li, Geng, Deng, and
  Liu}]{xu25e_interspeech}
Xu, H.; Li, Z.; Chen, Y.; Wang, H.; Li, G.; Geng, M.; Deng, C.; and Liu, X.
  2025.
\newblock {Effective and Efficient One-pass Compression of Speech Foundation
  Models Using Sparsity-aware Self-pinching Gates}.
\newblock In \emph{Interspeech 2025}, 1983--1987.

\bibitem[{Xu et~al.(2026{\natexlab{b}})Xu, Li, Wang, Chen, Deng, Geng, and
  Liu}]{xu26h_interspeech}
Xu, H.; Li, Z.; Wang, H.; Chen, Y.; Deng, C.; Geng, M.; and Liu, X.
  2026{\natexlab{b}}.
\newblock {Towards Data-free and Training-free Compression for Speech
  Foundation Models Using Parameter Clustering}.
\newblock In \emph{Interspeech 2026}, 4067--4071.

\bibitem[{Ye et~al.(2025)Ye, Zhu, Chan, Wang, Tan, Lei, Peng, Liu, Jin, Dai,
  Lin, Chen, Du, Xue, Chen, Li, Xie, Kong, Guo, and Xue}]{ye2025llasa}
Ye, Z.; Zhu, X.; Chan, C.-M.; Wang, X.; Tan, X.; Lei, J.; Peng, Y.; Liu, H.;
  Jin, Y.; Dai, Z.; Lin, H.; Chen, J.; Du, X.; Xue, L.; Chen, Y.; Li, Z.; Xie,
  L.; Kong, Q.; Guo, Y.; and Xue, W. 2025.
\newblock Llasa: Scaling Train-Time and Inference-Time Compute for Llama-based
  Speech Synthesis.
\newblock \emph{arXiv preprint arXiv:2502.04128}.

\bibitem[{Zen et~al.(2019)Zen, Dang, Clark, Zhang, Weiss, Jia, Chen, and
  Wu}]{zen2019libritts}
Zen, H.; Dang, V.; Clark, R.; Zhang, Y.; Weiss, R.~J.; Jia, Y.; Chen, Z.; and
  Wu, Y. 2019.
\newblock LibriTTS: A Corpus Derived from LibriSpeech for Text-to-Speech.
\newblock In \emph{Proc. Interspeech 2019}, 1526--1530.

\bibitem[{Zeng et~al.(2024)Zeng, Du, Liu, Wang, Jiang, Zhao, Dong, and
  Tang}]{zeng2024glm}
Zeng, A.; Du, Z.; Liu, M.; Wang, K.; Jiang, S.; Zhao, L.; Dong, Y.; and Tang,
  J. 2024.
\newblock Glm-4-voice: Towards intelligent and human-like end-to-end spoken
  chatbot.
\newblock \emph{arXiv preprint arXiv:2412.02612}.

\bibitem[{Zhuang et~al.(2025)Zhuang, Jia, Li, Zhang, Shen, Cao, and Liu}]{meap}
Zhuang, X.; Jia, Z.; Li, J.; Zhang, Z.; Shen, L.; Cao, Z.; and Liu, S. 2025.
\newblock {Mask-Enhanced Autoregressive Prediction: Pay Less Attention to Learn
  More}.
\newblock In \emph{Proceedings of the 42nd International Conference on Machine
  Learning}, 80516--80532.

\end{thebibliography}
\endgroup
\appendix
\setcounter{table}{0}
\renewcommand{\thetable}{S\arabic{table}}
\setcounter{figure}{0}
\renewcommand{\thefigure}{S\arabic{figure}}
\twocolumn[{
\section*{Technical Appendix}
\section{Matched BF16 End-to-End Timing}\label{app:bf16}
\begin{minipage}{\textwidth}
\centering
\small
\setlength{\tabcolsep}{4pt}
\begin{tabular}{@{}lllrrrrr@{}}\toprule
Model & Dataset & Method & $K$ & Latency (s) & RTF & Speedup & 95\% CI\\\midrule
\multirow{4}{*}{CosyVoice~2} & \multirow{4}{*}{SEED-TTS English} & Vanilla-FT & 0 & 1.994 & 0.457 & 1.00 & Reference\\
 & & MSMTP & 0 & 2.071 & 0.452 & 0.94 & [0.84, 1.04]\\
 & & MSMTP & 1 & 1.409 & 0.321 & 1.45 & [1.30, 1.61]\\
 & & MSMTP & 2 & \textbf{1.170} & \textbf{0.263} & \textbf{1.71} & [1.51, 1.95]\\
\midrule
\multirow{4}{*}{CosyVoice~2} & \multirow{4}{*}{SEED-TTS Chinese} & Vanilla-FT & 0 & 2.408 & 0.405 & 1.00 & Reference\\
 & & MSMTP & 0 & 2.579 & 0.426 & 0.96 & [0.89, 1.04]\\
 & & MSMTP & 1 & 1.682 & 0.284 & 1.39 & [1.27, 1.53]\\
 & & MSMTP & 2 & \textbf{1.359} & \textbf{0.228} & \textbf{1.77} & [1.61, 1.94]\\
\midrule
\multirow{4}{*}{CosyVoice~3} & \multirow{4}{*}{SEED-TTS English} & Vanilla-FT & 0 & 2.217 & 0.511 & 1.00 & Reference\\
 & & MSMTP & 0 & 2.177 & 0.490 & 1.01 & [0.85, 1.20]\\
 & & MSMTP & 1 & 1.735 & 0.383 & 1.27 & [1.08, 1.52]\\
 & & MSMTP & 2 & \textbf{1.667} & \textbf{0.362} & \textbf{1.34} & [1.11, 1.63]\\
\midrule
\multirow{4}{*}{CosyVoice~3} & \multirow{4}{*}{SEED-TTS Chinese} & Vanilla-FT & 0 & 2.652 & 0.429 & 1.00 & Reference\\
 & & MSMTP & 0 & 2.974 & 0.448 & 0.91 & [0.82, 1.02]\\
 & & MSMTP & 1 & 2.168 & 0.334 & 1.20 & [1.05, 1.39]\\
 & & MSMTP & 2 & \textbf{1.815} & \textbf{0.277} & \textbf{1.45} & [1.25, 1.69]\\
\bottomrule\end{tabular}
\normalsize\captionof{table}{Single-request latency, real-time factor (RTF), and speedup over matched Vanilla-FT at $K=0$. RTF is total synthesis time divided by total generated audio duration. Each speedup divides the summed FT latency by the summed MSMTP latency for the same 64 pairs. FT latency and RTF in each panel pool the FT measurements across all three pairings. Intervals resample the 32 texts with both repetitions together (10,000 paired bootstrap resamples).}\label{tab:appendix-timing}
\end{minipage}
}]
We timed the five-epoch CosyVoice~2 and CosyVoice~3 checkpoints used in the listening study (Table~\ref{tab:cv}). Each language contributed 32 SEED-TTS texts stratified by text length. For each text we ran the matched Vanilla-FT baseline and one MSMTP configuration consecutively on the same dedicated NVIDIA H800, alternating the order across two repetitions. The 12 MSMTP conditions yielded 768 pairs and 1,536 timed syntheses after warmup.

The timer covers text normalization, prompt feature extraction from resident audio, BF16 speech decoding, FP32 waveform synthesis, output transfer, and CPU--GPU synchronization. Model loading, disk access, and ASR scoring take place outside the timed interval. Both backbones use their native output head. CosyVoice~3 suppresses EOS at draft positions for $K>0$ and permits EOS at the main position.

At $K=2$, the mean latency was 1.17--1.36\,s on CosyVoice~2 and 1.67--1.82\,s on CosyVoice~3. The lower confidence limit for speedup exceeded one in all four panels. Table~\ref{tab:cv} pairs these operating points with full-set recognition error and listening scores. Pairing by text controls for differences in synthesis time between short and long inputs. Both repetitions of a text stay together in each bootstrap resample. The quality and latency columns describe the same weights and decoding settings, although recognition, listening and timing use different sample sizes.

\newpage
\section{Four-Epoch VocalNet-8B Results by Training Seed}\label{app:seeds}
The seeds identify independent training runs. Each run uses the same four-epoch endpoint and the same test questions. MSMTP decodes directly. TiDAR and YLKF use greedy prefix-tree verification. We report speech-transcription WER on the full 2,499 questions and time single requests on the 64-question paired panel. Each latency ratio uses that method's own autoregressive baseline at the same seed.

\begin{table}[ht]\centering
\small\setlength{\tabcolsep}{3pt}\begin{tabular}{@{}llrrr@{}}\toprule
Seed & Method & WER (\%) & GPU-hours & Speedup\\\midrule
2026 & MSMTP & \textbf{2.816} & \textbf{116.04} & 1.32$\times$\\
2026 & TiDAR & 3.012 & 160.61 & 1.01$\times$\\
2026 & YLKF & 3.285 & 467.35 & 0.97$\times$\\
\midrule
2027 & MSMTP & \textbf{2.878} & \textbf{115.57} & 1.30$\times$\\
2027 & TiDAR & 2.954 & 160.91 & 1.03$\times$\\
2027 & YLKF & 3.236 & 467.16 & 0.97$\times$\\
\bottomrule\end{tabular}
\normalsize\caption{VocalNet-8B four-epoch endpoints for MSMTP, TiDAR~\cite{liu2025tidar} and YLKF~\cite{samragh2025your} across two training seeds. The 2026 rows reproduce Table~\ref{tab:epochs}.}\label{tab:bothseeds}
\end{table}

WER is lower for MSMTP than for both baselines at each seed. The paired 95\% interval for the MSMTP--TiDAR difference excludes zero for seed 2026 and includes zero for seed 2027. Both MSMTP--YLKF intervals exclude zero.

\twocolumn[{
\section{Speech-Method Comparisons on CosyVoice}\label{app:earlycompetitors}
\begin{minipage}{\textwidth}
\centering
\setlength{\tabcolsep}{3pt}
\small
\begin{tabular}{@{}lllrrr@{}}\toprule
Model & Dataset & Metric & MSMTP & FlashTTS~\cite{flash} & Audio-NSP~\cite{audionsp}\\\midrule
CosyVoice~2 & SEED-TTS English & WER (\%) & 3.753 & \textbf{2.321} & 2.448\\
CosyVoice~2 & SEED-TTS Chinese & CER (\%) & 2.579 & \textbf{1.725} & 1.805\\
CosyVoice~3 & SEED-TTS English & WER (\%) & 3.388 & 1.914 & \textbf{1.728}\\
CosyVoice~3 & SEED-TTS Chinese & CER (\%) & 2.323 & 1.744 & \textbf{1.566}\\
\bottomrule\end{tabular}
\normalsize\captionof{table}{Earlier one-epoch speech adaptations at decoding width three. Entries are corpus WER/CER in percent. Both MSMTP adaptations use split training heads.}\label{tab:early-competitors}
\end{minipage}
\par\medskip
\begin{minipage}{\textwidth}
\centering
\small
\setlength{\tabcolsep}{3pt}
\begin{tabular}{@{}llrrrr@{}}\toprule
Model & Method & \multicolumn{2}{c}{SEED-TTS English} & \multicolumn{2}{c}{SEED-TTS Chinese}\\
\cmidrule(lr){3-4}\cmidrule(l){5-6}
 & & WER (\%) & s/utterance & CER (\%) & s/utterance\\\midrule
\multirow{4}{*}{CosyVoice~3} & MSMTP & 3.126 & \textbf{1.30} & 2.451 & \textbf{1.61}\\
 & PARD~\cite{pard} & 1.753 & 1.75 & 1.121 & 2.95\\
 & PARD-2~\cite{pard2}, target-independent & \textbf{1.694} & 1.78 & 1.147 & 2.92\\
 & PARD-2~\cite{pard2}, target-dependent & 1.872 & 1.67 & \textbf{1.086} & 2.65\\
\bottomrule\end{tabular}
\normalsize\captionof{table}{CosyVoice~3 speech adaptations at nominal width three. Recognition errors use the full test sets. Latency is mean single-request time to a waveform on an H800, including draft verification where used. Each method is timed twice on the same 32 texts per language. Lower values are better in each column.}\label{tab:pard-cv3}
\end{minipage}
}]
\subsection{One-Epoch Speech Adaptations}
Table~\ref{tab:early-competitors} preserves the early-budget comparison on CosyVoice~2 and CosyVoice~3. All methods use training seed 1986, the same filtered LibriTTS corpus and a maximum decoding width of three. The checkpoints have completed one epoch. Both MSMTP adaptations here use split training heads, whereas the five-epoch CosyVoice~3 listening-study configuration uses shared training heads. These are separate experiments.

At this earlier budget, MSMTP's recognition error is higher than the two adapted baselines in all four model--dataset combinations. Table~\ref{tab:competitors} reports the completed five-epoch CosyVoice~2 comparison used in the final author response. Its ordering differs by language, so neither table supports a claim that MSMTP has uniformly lower recognition error.

\subsection{Direct and Verified Decoding on CosyVoice~3}
Table~\ref{tab:pard-cv3} uses the FP32 protocol of Table~\ref{tab:competitors}(b). MSMTP decodes with its native head at $K=2$. PARD and both PARD-2 variants propose three speech tokens with a six-layer drafter and verify them with the target model. All rows use seed 1986 and explicit repetition-aware sampling.

\section{Training Configuration and Mask Placement}

Table~\ref{tab:backbone_configs} specifies the original adaptation recipes, trained on eight NVIDIA A800 80\,GB GPUs. VocalNet-FT updates the speech projector, decoder and native MTP blocks. The mask-layout controls update the projector and decoder after removing the native MTP blocks. On CosyVoice~2 and CosyVoice~3, fine-tuning updates the speech LLM. The five-epoch listening and timing runs are documented in Appendix~\ref{app:bf16}.

\begin{table}[!ht]
  \centering
  \setlength{\tabcolsep}{2pt}
  \small
  \begin{tabular}{@{}l l c c c c c@{}}
    \toprule
    Backbone & Adapt. & LR & Ep. & $\lambda_{MTP}$ & $N$ & \makecell{Bid.\\attn} \\
    \midrule
    VocalNet-1B/8B & full           & $2{\times}10^{-4}$ & 4  & 0.1  & 5 & \checkmark \\
    CosyVoice~2    & full           & $1{\times}10^{-6}$ & 10 & 0.01 & 3 & \ding{55}  \\
    CosyVoice~3    & full           & $1{\times}10^{-6}$ & 10 & 0.01 & 3 & \ding{55}  \\
    GLM-4-Voice    & LoRA $16/32$   & $1{\times}10^{-4}$ & 10 & 0.1  & 5 & \checkmark \\
    Step-Audio~2 mini   & LoRA $32/64$   & $1{\times}10^{-4}$ & 10 & 0.1  & 5 & \checkmark \\
    \bottomrule
  \end{tabular}
  \normalsize\caption{Original training settings. LR is the learning rate, Ep.\ is the number of epochs, and $N$ is the training block length. LoRA entries give rank and scaling $\alpha$, with dropout 0.05. The last column indicates bidirectional attention within a mask block.}
\label{tab:backbone_configs}
\end{table}

\subsection{Sampling Mask Locations}
Algorithm~\ref{alg:mask_replacement} shuffles candidate anchors for each sequence. Distance counts the unmasked tokens between a candidate block and its nearest accepted block. The first block has no competing neighbor. A one-token gap prevents adjacent blocks from merging. At $N=5$ across 196 sequence lengths from 50 to 2,000, a target mask fraction of 0.30 yielded a mean of 0.2963. The small difference follows from rounding the number of blocks down to an integer.

\begin{algorithm}[!ht]
\caption{Dynamic Interleaved Block Replacement}
\label{alg:mask_replacement}
\begin{algorithmic}[1]
\REQUIRE Sequence $\mathbf{x}=[x_1,\dots,x_T]$; training block length $N$; target ratio $\rho$; minimum gap $\tau\ge1$ in real tokens ($\tau{=}1$ throughout)
\ENSURE Masked sequence $\tilde{\mathbf{x}}$
\STATE $G\gets\lfloor\rho T/N\rfloor$;\ \ $\mathcal{M}\gets\emptyset$;\ \ $count\gets0$ \COMMENT{$G$ mask groups}
\STATE \textbf{if} $G=0$ \textbf{then return} $\mathbf{x}$
\STATE Randomly shuffle candidate anchors $\mathcal{C}=\{1,\dots,T-N\}$
\FOR{$t\in\mathcal{C}$}
    \STATE $B\gets\{t{+}1,\dots,t{+}N\}$ \COMMENT{candidate block}
    \IF{$\mathrm{dist}(B,\mathcal{M})\ge\tau$}
        \STATE $\mathcal{M}\gets\mathcal{M}\cup B$;\ \ $count\gets count{+}1$
        \STATE \textbf{if} $count=G$ \textbf{then break}
    \ENDIF
\ENDFOR
\STATE $\tilde{x}_i\gets\texttt{[M]}$ if $i\in\mathcal{M}$ else $x_i$, for $i=1,\dots,T$
\STATE \textbf{return} $\tilde{\mathbf{x}}$
\end{algorithmic}
\end{algorithm}

\subsection{Usable Speech Context}
We measured the longest clean speech input that completed one training step on a single 140\,GB NVIDIA L20X at batch size one. At 200 clean tokens the three mask layouts each required 13.42\,GB above the model-load baseline. Near the memory limit the layouts accommodated similar effective sequence lengths, with different amounts of real speech context.

\begin{table}[!ht]
  \centering
  
  \small
\setlength{\tabcolsep}{1pt}
    \begin{tabular}{@{}lccc@{}}
    \toprule
    Method & Expansion & \makecell{Max clean\\ len} & \makecell{Max effective\\ len} \\
    \midrule
    +MSMTP (Ours)         & $1\times$ & \textbf{9500} & 9500 \\
    TiDAR layout                & $2\times$ & 4700 & 9400 \\
    YLKF layout                 & $6\times$ & 1581 & 9486 \\
    VocalNet (native MTP) & $1\times$ & 6700 & 6700 \\
    \bottomrule
  \end{tabular}%
  
  \normalsize\caption{Longest clean and effective speech-token sequences tested before out-of-memory failure on VocalNet-8B. The native VocalNet model also trains its original MTP blocks.}
\label{tab:mem_oom}
\end{table}

\section{VocalNet Mechanism Controls}

The mask-layout experiments use the same decoder and native next-token head at inference. On 200 held-out OpenAudioBench utterances, we measured final-layer attention to the text condition as a fraction of attention to text and speech together. The top-token probability measures how concentrated the next-token distribution is. The released VocalNet model has the lowest top-token probability, while MSMTP allocates the most attention to text.

\begin{table}[!ht]
  \centering

  \setlength{\tabcolsep}{2pt}

  \begin{tabular}{lcc}
    \toprule
    Model & Cross-modal Attn.\ Ratio & Argmax Prob \\
    \midrule
    VocalNet-8B    & 0.0912 & 0.2913 \\
    TiDAR          & 0.0856 & 0.3944 \\
    YLKF           & 0.0845 & 0.3778 \\
    MSMTP & 0.1072 & 0.3226 \\
    \bottomrule
  \end{tabular}
  
  \normalsize\caption{Final-layer text attention and top-token probability under unmasked autoregressive decoding on VocalNet-8B, averaged across utterances.}
\label{tab:100_samples_stats}
\end{table}

\subsection{Perturbing the Acoustic History}
The decoder was teacher-forced on 60 held-out utterances. We replaced a fraction $r$ of past speech tokens with random speech unit IDs. We evaluated next-token cross-entropy and accuracy only at positions whose current input was uncorrupted.

\begin{table}[!ht]
\centering
\small
\setlength{\tabcolsep}{2pt}
\begin{tabular}{@{}lccccccc@{}}
\toprule
Method & $0.0$ & $0.1$ & $0.2$ & $0.3$ & $0.4$ & $0.5$ & $\Delta$CE \\
\midrule
\multicolumn{8}{@{}l}{\emph{NTP cross-entropy (nats)\,$\downarrow$}}\\
MSMTP & 2.588 & 2.784 & \textbf{3.056} & \textbf{3.426} & \textbf{3.882} & \textbf{4.472} & $\mathbf{+1.88}$ \\
YLKF layout & 2.480 & \textbf{2.779} & 3.179 & 3.702 & 4.344 & 5.113 & $+2.63$ \\
TiDAR layout & \textbf{2.466} & 2.788 & 3.211 & 3.753 & 4.383 & 5.146 & $+2.68$ \\
\midrule
\multicolumn{8}{@{}l}{\emph{NTP next-token accuracy\,$\uparrow$ (retained \%)}}\\
MSMTP & 0.247 & 0.230 & 0.206 & \textbf{0.183} & \textbf{0.159} & \textbf{0.132} & \textbf{53}\% \\
YLKF layout & 0.272 & 0.242 & 0.210 & 0.182 & 0.143 & 0.116 & 43\% \\
TiDAR layout & \textbf{0.275} & \textbf{0.243} & \textbf{0.213} & 0.181 & 0.145 & 0.118 & 43\% \\
\bottomrule
\end{tabular}
\normalsize\caption{Cross-entropy and next-token accuracy as a function of the history corruption rate $r$. The final column gives the loss increase in nats and the fraction of clean accuracy retained at $r=0.5$.}
\label{tab:robustness}
\end{table}

\subsection{Changing Only the Output Head}
\begin{figure}[!ht]
\centering
\includegraphics[width=\columnwidth]{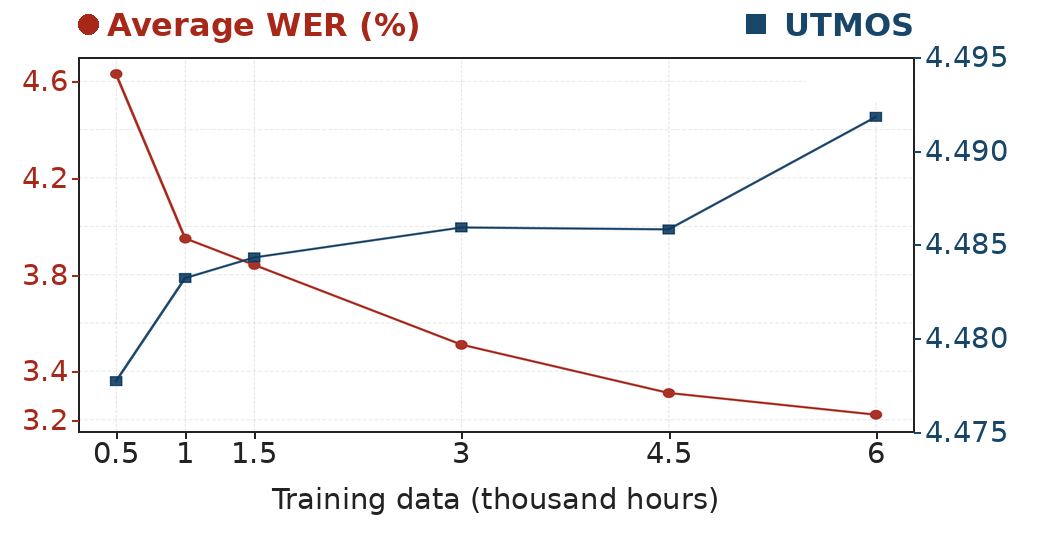}
\caption{VocalNet-8B trained on 500 to 6,000 hours of speech. Average WER decreases at each scale. UTMOS varies by less than 0.02.}
\label{fig:data_scaling}
\end{figure}

A separate VocalNet-8B test keeps the backbone, sampling and cache rollback fixed and varies the projection used at draft positions. Training a fresh head on the inference layout lowers its average WER from 9.84\% to 8.85\%. The same checkpoint using its native head reaches 6.37\%. Figure~\ref{fig:data_scaling} varies the training data volume in a separate experiment.

\begin{table}[!ht]
\centering
\small
\setlength{\tabcolsep}{2.2pt}
\begin{tabular}{@{}lrrrr@{}}
\toprule
Output head & Llama Q. & Trivia & Web Q. & Mean \\
\midrule
Native AR & \textbf{5.74} & \textbf{8.33} & \textbf{5.05} & \textbf{6.37} \\
\midrule
Fresh, inference layout & 9.70 & 10.83 & 6.01 & 8.85 \\
Fresh, training layout & 10.20 & 12.86 & 6.47 & 9.84 \\
Trained, per position & 7.23 & 13.57 & 9.43 & 10.08 \\
Trained, head 1 & 12.77 & 15.00 & 6.68 & 11.48 \\
\bottomrule
\end{tabular}%
\normalsize\caption{Head-routing comparison on 50 held-out questions per task in one evaluation round. Columns report WER (\%) on Llama Questions, TriviaQA and WebQuestions and their unweighted mean.}
\label{tab:m4_head_routing}
\end{table}

\twocolumn[{
\section{Paired Recognition Error and Speech Quality}
\begin{minipage}{\textwidth}
\centering\small

\setlength{\tabcolsep}{3pt}
\begin{tabular}{lccccc}
\toprule
Method & AlpacaEval & Llama Q. & TriviaQA & Web Q. & Pooled \\
\midrule
Vanilla & 4.70 & 2.70 & 4.07 & \textbf{2.92} & 3.77 \\
TiDAR & 5.44 & 4.88 & 4.59 & 3.49 & 4.73 \\
YLKF & 4.48 & \textbf{2.61} & 3.80 & 3.53 & 3.78 \\
MSMTP (ours) & \textbf{4.34} & 2.65 & \textbf{3.70} & 2.97 & \textbf{3.57} \\
\midrule
\multicolumn{6}{l}{\textit{$\Delta$WER = MSMTP $-$ baseline\quad(95\% CI; * significant)}}\\
\quad vs Vanilla & -0.36 \small[-0.97,+0.24] & -0.05 \small[-0.66,+0.54] & -0.37 \small[-0.79,+0.05] & +0.05 \small[-0.25,+0.41] & -0.19 \small[-0.49,+0.10] \\
\quad vs TiDAR & -1.10 \small[-2.50,+0.08] & -2.23* \small[-3.08,-1.45] & -0.89* \small[-1.27,-0.50] & -0.52* \small[-0.92,-0.09] & -1.15* \small[-1.77,-0.62] \\
\quad vs YLKF & -0.14 \small[-1.25,+0.80] & +0.04 \small[-0.41,+0.56] & -0.09 \small[-0.49,+0.28] & -0.56 \small[-1.46,+0.13] & -0.20 \small[-0.72,+0.25] \\
\bottomrule
\end{tabular}
  \normalsize\captionof{table}{VocalNet-8B mask-layout controls on OpenAudioBench. WER uses the model text as reference and Whisper-large-v3 output as hypothesis after lowercasing and removing punctuation. Differences are percentage points with 95\% intervals.}
\label{tab:vn8b-wer-sig}
\end{minipage}
\par\medskip
\begin{minipage}{\textwidth}
\centering\small

\setlength{\tabcolsep}{3pt}
\begin{tabular}{llcccc}
\toprule
Lang & Comparison & $n$ & base$\to$treat & $\Delta$ (95\% CI) & Wilcoxon $p$ \\
\midrule
\multirow{4}{*}{\makecell[l]{SEED-TTS English\\WER (\%)}} & FT $K=0$ vs. MSMTP $K=0$ & 1088 & 1.68$\to$2.13 & +0.46* \small[+0.11,+0.84] & 0.013 \\
 & FT $K=0$ vs. MSMTP $K=2$ & 1088 & 1.68$\to$3.46 & +1.78* \small[+1.31,+2.27] & 4e-15 \\
 & MSMTP $K=0$ vs. $K=1$ & 1088 & 2.13$\to$2.08 & -0.05 \small[-0.43,+0.32] & 0.88 \\
 & MSMTP $K=0$ vs. $K=2$ & 1088 & 2.13$\to$3.46 & +1.32* \small[+0.83,+1.82] & 4e-09 \\
\midrule
\multirow{4}{*}{\makecell[l]{SEED-TTS Chinese\\CER (\%)}} & FT $K=0$ vs. MSMTP $K=0$ & 2020 & 1.10$\to$1.13 & +0.03 \small[-0.10,+0.16] & 0.9 \\
 & FT $K=0$ vs. MSMTP $K=2$ & 2020 & 1.10$\to$2.22 & +1.12* \small[+0.93,+1.32] & 2e-31 \\
 & MSMTP $K=0$ vs. $K=1$ & 2020 & 1.13$\to$1.56 & +0.43* \small[+0.25,+0.61] & 7e-07 \\
 & MSMTP $K=0$ vs. $K=2$ & 2020 & 1.13$\to$2.22 & +1.09* \small[+0.90,+1.29] & 5e-32 \\
\bottomrule
\end{tabular}%
  \normalsize\captionof{table}{CosyVoice~3 ten-epoch SEED-TTS results from Table~\ref{tab:origcv}. English uses word errors and Chinese uses character errors. The interval is for treatment minus baseline in percentage points. Wilcoxon signed-rank tests use the paired utterance scores.}
\label{tab:cv3-artts-sig}
\end{minipage}
}]

Tables~\ref{tab:vn8b-wer-sig} and~\ref{tab:cv3-artts-sig} report corpus-level differences using 10,000 paired bootstrap samples of utterances (seed 20260711). Each resample uses the same text IDs for the two configurations. An asterisk marks an interval excluding zero. For VocalNet, basic transcript normalization gives 3.57\% pooled WER for MSMTP. Table~\ref{tab:layout} uses answer-alignment normalization and gives 3.22\%.

On SEED-TTS English, most additional errors from $K=0$ to $K=2$ are substitutions and deletions. At the same $K=2$, the Medusa head control inserts 2.13 words per 100 reference words, compared with 0.23 for MSMTP (Table~\ref{tab:errtype}).

\begin{table}[!ht]\centering\small
\setlength{\tabcolsep}{4pt}

\begin{tabular}{l ccccc}
\toprule
Method ($K$) & WER & Sub & Ins & Del & Ins-sh. \\
\midrule
Vanilla-FT ($K{=}0$)      & $1.68$  & $1.31$  & $0.09$  & $0.27$ & $5.6\%$ \\
$+$MSMTP ($K{=}0$)         & $2.13$  & $1.55$  & $0.08$  & $0.50$ & $4.0\%$ \\
$+$MSMTP ($K{=}1$)         & $2.08$  & $1.49$  & $0.16$  & $0.43$ & $7.7\%$ \\
$+$MSMTP ($K{=}2$)         & $3.46$  & $2.26$  & $0.23$  & $0.97$ & $6.6\%$ \\
\midrule
Medusa control ($K{=}2$)  & $13.75$ & $9.44$  & $2.13$  & $2.18$ & $15.5\%$ \\
\bottomrule
\end{tabular}
  \normalsize\caption{CosyVoice~3 on SEED-TTS English. Substitutions, insertions and deletions are reported per 100 reference words. Ins-sh.\ is the percentage of all edits that are insertions. All rows cover the same 1,088 texts.}
\label{tab:errtype}
\end{table}

\newpage
\subsection{Speaking Rate and Pitch}
We extracted fundamental frequency with pyworld on the same 300 English texts at each decoding width. From $K=0$ to $K=2$, MSMTP's speaking rate increases by 0.12 words/s (paired 95\% interval $[0.06,0.18]$). The paired change in pitch standard deviation is $-0.04$ semitones ($[-0.18,0.10]$). The Medusa control reaches 3.54 words/s at $K=2$ and 5.70 at $K=3$.

\begin{table}[!ht]\centering\small
\setlength{\tabcolsep}{4pt}

\begin{tabular}{l cccc}
\toprule
Method ($K$) & F0 std & F0 range & Voiced & words/s \\
\midrule
$+$MSMTP ($K{=}0$)        & $3.29$ & $9.86$ & $0.591$ & $2.43$ \\
$+$MSMTP ($K{=}2$)        & $3.25$ & $9.66$ & $0.578$ & $2.55$ \\
$+$MSMTP ($K{=}3$)        & $3.36$ & $9.96$ & $0.571$ & $2.51$ \\
\midrule
Medusa control ($K{=}2$) & $3.20$ & $9.24$ & $0.585$ & $3.54$ \\
Medusa control ($K{=}3$) & $3.06$ & $9.34$ & $0.575$ & $5.70$ \\
\bottomrule
\end{tabular}
  \normalsize\caption{Prosody on 300 paired SEED-TTS English texts from the ten-epoch CosyVoice~3 runs. F0 standard deviation and the 5th--95th percentile range are measured in semitones. Voiced is the fraction of voiced frames.}
\label{tab:prosody}
\end{table}

\paragraph{Spoken answer content.}
On three OpenAudioBench tasks, we checked whether the normalized Whisper transcript of each VocalNet-8B answer contained a gold answer. Matching by question and decode seed yielded 850 pairs from 300 questions. The transcript contained a gold answer in 414 pairs at $K=0$ (48.71\%) and 426 at $K=2$ (50.12\%).

\twocolumn[{
\section{Latency and Verification Controls}
\begin{minipage}{\textwidth}
\centering
  \small
  \setlength{\tabcolsep}{3.5pt}
    \begin{tabular}{@{}llrrrrrr@{}}
    \toprule
    Tokens & Method & Prefill & Forward & Rollback & MTP-layer & Other & Total \\
    \midrule
    \multirow{2}{*}{15}   & VocalNet & 2.12 & 11.12 & -- & 10.74 & 7.81 & 31.79 \\
                          & MSMTP & 1.98 & 10.35 & 0.88 & 0.00 & 10.04 & \textbf{23.25} \\
    \midrule
    \multirow{2}{*}{100}  & VocalNet & 2.12 & 75.86 & -- & 63.67 & 44.89 & 186.54 \\
                          & MSMTP & 2.13 & 76.38 & 6.47 & 0.00 & 68.11 & \textbf{153.10} \\
    \midrule
    \multirow{2}{*}{500}  & VocalNet & 2.11 & 373.82 & -- & 308.94 & 215.94 & 900.81 \\
                          & MSMTP & 2.13 & 374.29 & 31.89 & 0.00 & 332.76 & \textbf{741.06} \\
    \midrule
    \multirow{2}{*}{1000} & VocalNet & 2.82 & 1076.29 & -- & 900.10 & 643.47 & 2622.68 \\
                          & MSMTP & 2.86 & 969.27 & 84.93 & 0.00 & 880.25 & \textbf{1937.31} \\
    \midrule
    \multirow{2}{*}{2000} & VocalNet & 4.38 & 2104.06 & -- & 1722.64 & 1247.96 & 5079.03 \\
                          & MSMTP & 2.73 & 2048.01 & 185.61 & 0.00 & 1833.59 & \textbf{4069.94} \\
    \bottomrule
  \end{tabular}%
  
  \normalsize\captionof{table}{VocalNet-8B talker time by module in milliseconds at nominal width three. Other includes sampling and cache management. A dash denotes an unused module.}
\label{tab:latency_decomp_full}
\end{minipage}
}]

Table~\ref{tab:latency_decomp_full} isolates the VocalNet-8B talker on one NVIDIA L20X at batch size one. Each length uses 20 warmups and 100 timed runs. The native MTP path runs additional transformer layers. MSMTP incurs a smaller cache-rollback cost. The end-to-end timings in Tables~\ref{tab:epochs} and~\ref{tab:cv} include waveform synthesis.

\subsection{Long-Form Synthesis}
The CosyVoice~2 measurements in Table~\ref{tab:cosy2-main} include the language model, flow and vocoder. The operating point with the lowest WER and the one with the lowest real-time factor occur at different decoding widths.

\begin{table}[!ht]
\centering
\small
\setlength{\tabcolsep}{3pt}

\begin{tabular}{@{} l c ccc @{}}
\toprule
Model & Nominal width
& RTF $\downarrow$ & WER (\%) $\downarrow$ & NMOS $\uparrow$ \\
\midrule
CosyVoice~2      & $1\times$ & 0.99 & 7.26 & 3.88 \\
CosyVoice~2-FT   & $1\times$ & 1.01 & 7.55 & \textbf{3.89} \\
\midrule
\multirow{2}{*}{$+$MSMTP} & $2\times$ & 0.67 & \textbf{6.65} & 3.87 \\
                          & $3\times$ & \textbf{0.53} & 7.86 & 3.87 \\
\bottomrule
\end{tabular}
  \normalsize\caption{CosyVoice~2 on Long-TTS English. The nominal width is $K+1$. RTF is synthesis time divided by generated audio duration, WER is measured with Whisper-large-v3 and NMOS is the DNSMOS speech-quality score for this panel.}
\label{tab:cosy2-main}
\end{table}

\newpage
\subsection{A Shared Target for Draft Verification}
Two drafters trained for ten epochs propose four tokens per cycle to a frozen Llasa-1B target~\cite{ye2025llasa}. With modified rejection sampling at top-$k=25$, both commit 1.08 tokens per target call on SEED-TTS English. The cost of verification outweighs the saved target calls in this setting.

\begin{table}[!ht]\centering
\setlength{\tabcolsep}{3pt}
\small\begin{tabular}{@{}lrrrr@{}}\toprule
Drafter & Acc./cycle & Tok./call & Speed & WER (\%)\\\midrule
Target only & n/a & 1.00 & \textbf{1.00}$\times$ & 4.63\\
Medusa heads & 0.085 & \textbf{1.08} & 0.47$\times$ & 4.58\\
MSMTP & \textbf{0.088} & \textbf{1.08} & 0.46$\times$ & \textbf{3.87}\\\bottomrule
\end{tabular}
\normalsize\caption{Llasa-1B verification on 1,088 SEED-TTS English utterances. Acc./cycle is the mean number of accepted drafts. Speed is relative to target-only sampling and includes the drafting and verification passes.}
\label{tab:llasa-strict}
\end{table}

\section{Error Counts for the Matched Listening Checkpoints}
Table~\ref{tab:matched-edits} breaks down the full-set recognition scores in Table~\ref{tab:cv} for the same five-epoch checkpoints. Each cell lists substitutions, deletions and insertions in that order. The unit is a word for English and a character for Chinese.

\noindent\begin{minipage}{\columnwidth}\centering\small
\setlength{\tabcolsep}{2.5pt}
\begin{tabular}{@{}llrr@{}}\toprule
Model & Method & \makecell{SEED-TTS\\English} & \makecell{SEED-TTS\\Chinese}\\\midrule
\multirow{4}{*}{CosyVoice~2} & FT $K=0$ & 228/30/24 & 529/19/14\\
 & MSMTP $K=0$ & 224/37/24 & 526/21/11\\
 & MSMTP $K=1$ & 225/58/33 & 514/20/16\\
 & MSMTP $K=2$ & 225/71/16 & 556/23/25\\
\midrule
\multirow{4}{*}{CosyVoice~3} & FT $K=0$ & 152/34/8 & 456/38/18\\
 & MSMTP $K=0$ & 160/42/9 & 432/25/8\\
 & MSMTP $K=1$ & 167/71/10 & 481/30/91\\
 & MSMTP $K=2$ & 238/68/33 & 673/54/370\\
\bottomrule\end{tabular}
\normalsize\captionof{table}{Full SEED-TTS edit counts at each operating point. FT denotes Vanilla-FT. Naturalness in Table~\ref{tab:cv} was rated on a 20-text subset per model and language.}\label{tab:matched-edits}
\end{minipage}

\clearpage
\section{Inference Speed Across Output Lengths}
A block width of three specifies how many speech tokens a decoder can emit per forward pass. Two measurements isolate different effects of this choice. The VocalNet-8B probe fixes the token count and times the talker. The CosyVoice~2 experiment synthesizes waveforms for real texts and measures time per second of output audio.

\subsection{Fixed-Length VocalNet Decoding}
\begin{figure}[!ht]\centering
\includegraphics[width=\columnwidth]{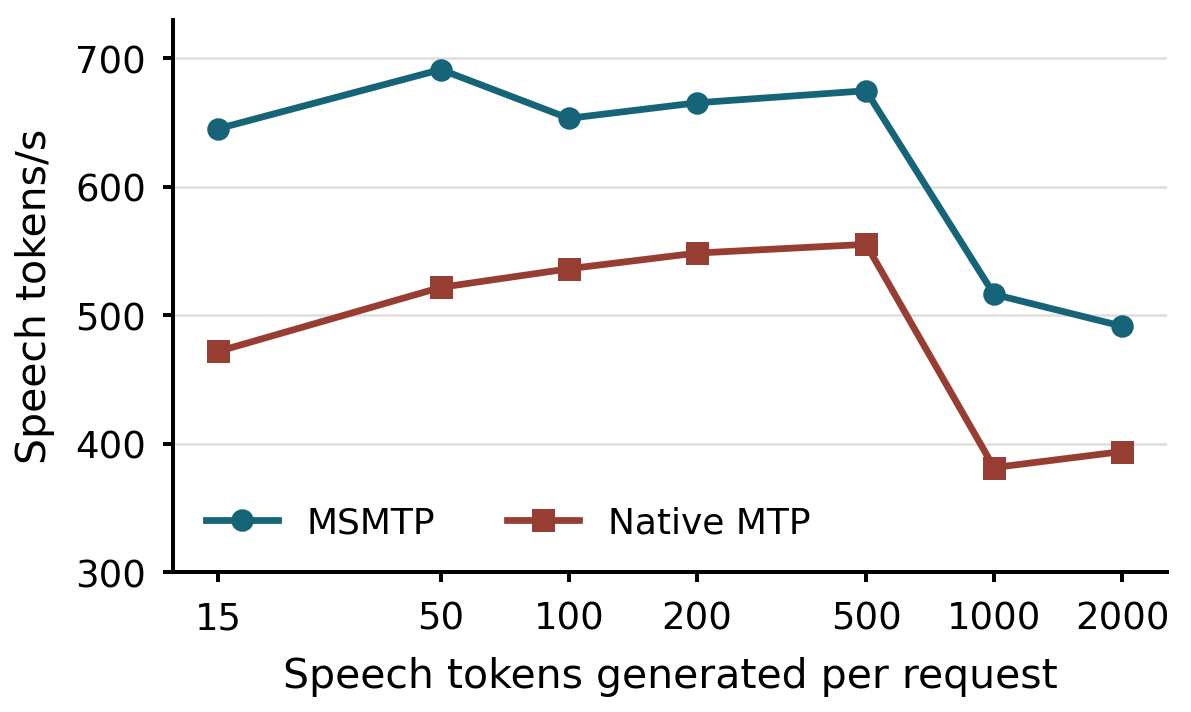}
\caption{VocalNet-8B talker throughput at seven output lengths. Both methods use nominal width three. The horizontal axis uses logarithmic spacing.}\label{fig:longseq}
\end{figure}

Both paths in Figure~\ref{fig:longseq} produce three tokens per forward. The native VocalNet-8B path executes its original MTP layers. MSMTP uses the native next-token head and rolls back temporary mask entries in the cache. We provide the talker with a fixed-shape text-conditioning tensor and disable end-of-speech stopping. Each point averages 100 runs on a single NVIDIA L20X after 20 warmup runs.

At 15 tokens, the native path takes 31.79\,ms and MSMTP takes 23.25\,ms, a $1.37\times$ speedup. At 2,000 tokens the ratio is $1.25\times$. The speed advantage persists across the seven lengths, although it varies from $1.21\times$ to $1.37\times$. Table~\ref{tab:latency_decomp_full} shows where the difference arises. At 500 tokens the native MTP layers take 308.94\,ms. In the MSMTP path rollback takes 31.89\,ms, while forward and sampling costs remain.

The curves measure generated tokens per elapsed second. In an application that returns a waveform, text processing, the acoustic model and the vocoder can also contribute to the response time. Table~\ref{tab:cv} times that endpoint on an H800 for the five-epoch listening-study models.

\newpage
\subsection{Length Effects in Full CosyVoice~2 Synthesis}
A separate ten-epoch CosyVoice~2 checkpoint generated the same 1,438 utterances at $K=0,2,3$ on SEED-TTS English and Long-TTS English in the archived L20/L20X timing study. We grouped each utterance by its sequential output duration, converted to speech tokens at 25\,Hz. Keeping that group fixed pairs the same texts at every width, even when decoding changes the duration.

\begin{table}[!ht]\centering\small\setlength{\tabcolsep}{3pt}
\begin{tabular}{@{}lrrrrr@{}}\toprule
 & &\multicolumn{3}{c}{Mean RTF}&Speedup\\
Speech tokens & Texts & $K=0$ & $K=2$ & $K=3$ & $K=2$\\\midrule
$<$100 & 333 & 0.507 & 0.352 & \textbf{0.342} & 1.44$\times$\\
100--200 & 733 & 0.411 & 0.263 & \textbf{0.248} & 1.56$\times$\\
200--400 & 22 & 0.388 & 0.281 & \textbf{0.248} & 1.38$\times$\\
400--800 & 2 & 0.320 & \textbf{0.170} & 0.252 & 1.88$\times$\\
800--1600 & 19 & 0.316 & \textbf{0.166} & 0.196 & 1.90$\times$\\
$\geq$1600 & 329 & 0.308 & 0.164 & \textbf{0.138} & 1.88$\times$\\
\bottomrule\end{tabular}
\caption{CosyVoice~2 end-to-end real-time factor by sequential output length. Speedup divides the mean $K=0$ RTF by the mean $K=2$ RTF within each group.}\label{tab:length-bins}
\end{table}

Across all utterances, mean RTF falls from 0.408 at $K=0$ to 0.260 at $K=2$ and 0.244 at $K=3$. Paired 95\% bootstrap intervals for the two speedups are $[1.54,1.60]\times$ and $[1.64,1.71]\times$. The $K=2$ ratio is $1.44\times$ for the 333 shortest utterances and $1.88\times$ for the 329 longest. The intermediate groups show no monotonic trend. Only two utterances fall in the 400--800 group.

In the longest group, mean per-utterance WER rises from 7.37\% at $K=0$ to 8.00\% at $K=2$ and 10.69\% at $K=3$. These figures describe the length-binned sample. Table~\ref{tab:cv} reports full-test-set corpus error and uses a matched Vanilla-FT latency baseline.

\paragraph{Recognition by length.}
Table~\ref{tab:bin-errors} gives the recognition scores for the same texts and widths as Table~\ref{tab:length-bins}. Each utterance contributes one WER to its group mean. In the two shortest groups, $K=2$ reduces mean RTF but raises mean WER. For the 400--800 group, the direction of the WER change is based on just two texts. Pooling whole-test-set word edits, as in Table~\ref{tab:cv}, weights longer references more heavily.

\begin{table}[!ht]\centering\small\setlength{\tabcolsep}{4pt}
\begin{tabular}{@{}lrrr@{}}\toprule
Speech tokens & $K=0$ & $K=2$ & $K=3$\\\midrule
$<$100 & \textbf{1.67} & 3.90 & 6.11\\
100--200 & \textbf{3.05} & 5.05 & 6.56\\
200--400 & 6.78 & 7.42 & \textbf{6.59}\\
400--800 & \textbf{0.81} & 3.02 & 4.59\\
800--1600 & \textbf{2.77} & 3.53 & 5.80\\
$\geq$1600 & \textbf{7.37} & 8.00 & 10.69\\
\bottomrule\end{tabular}
\caption{CosyVoice~2 mean utterance WER (\%) in each output-length group. Sample sizes and paired end-to-end speeds appear in Table~\ref{tab:length-bins}.}\label{tab:bin-errors}
\end{table}

\clearpage
\section{Output Heads, Mask Layouts and Verified Decoding}
\subsection{What the VocalNet Controls Isolate}
Two choices change between training and deployment. A mask block moves from the training history to the end of the committed prefix, and the implementation selects a projection head for its predictions. Either choice can vary while the other stays fixed.

On 4,435 held-out VocalNet-8B mask positions, the hidden states under the two layouts have cosine similarity 0.985. Comparing layouts gives logit KL divergences of 0.093 with the native head and 0.075 with the auxiliary head. Comparing the heads under the same layout gives 0.294. These quantities describe predictions at individual positions under teacher forcing. Sequence-level recognition error measures what happens after predictions enter the generated history.

\begin{table}[!ht]\centering\small\setlength{\tabcolsep}{3pt}
\begin{tabular}{@{}lrrrr@{}}\toprule
 & \multicolumn{2}{c}{Native head} & \multicolumn{2}{c}{Native + auxiliary}\\
Training layout & WER (\%) & UTMOS & WER (\%) & UTMOS\\\midrule
TiDAR & \textbf{4.24} & \textbf{4.47} & 5.18 & 4.46\\
YLKF & \textbf{3.75} & \textbf{4.48} & 4.03 & 4.47\\
MSMTP & \textbf{3.22} & \textbf{4.49} & 5.10 & 4.47\\\bottomrule
\end{tabular}
\caption{VocalNet-8B on OpenAudioBench. Each row compares two inference routes for one trained checkpoint under direct decoding.}\label{tab:layout-routing}
\end{table}

Within each row, switching to the native head alone lowers WER. The decrease is 0.94 percentage points for the TiDAR layout, 0.28 for the YLKF layout and 1.88 for MSMTP. UTMOS changes by at most 0.02. Table~\ref{tab:m4_head_routing} isolates the effect further by fitting a fresh projection to each layout.

Table~\ref{tab:epochs} addresses the cost of adapting competing methods. It uses the TiDAR and YLKF training objectives and invokes target verification during decoding. For seed 2026, MSMTP reaches 2.816\% WER after 116.04 GPU-hours, while the TiDAR and YLKF adaptations reach 3.012\% and 3.285\% after 160.61 and 467.35 GPU-hours. The second seed in Table~\ref{tab:bothseeds} has the same ordering. These endpoints compare equal training epochs. The inference timings include verification for TiDAR and YLKF and waveform synthesis, with each method compared against its own sequential baseline. The direct-decoding WER values in Table~\ref{tab:layout-routing} apply only to the layout controls.

\newpage
\subsection{How the Head Choice Transfers to CosyVoice~2}
The CosyVoice~2 design study uses LibriTTS test-clean. Three causal $N=3$ routes compare predictions made by the native head alone, both kinds of head, or the first auxiliary head alone. Native-only inference yields 2.85\% WER. Retaining both kinds of head gives 4.25\%, and using the first auxiliary head alone gives 26.49\%.

\begin{table}[!ht]\centering\small\setlength{\tabcolsep}{3pt}
\begin{tabular}{@{}llrrr@{}}\toprule
Inference head(s) & Block attention & $N$ & RTF & WER (\%)\\\midrule
Native + auxiliary & Causal & 3 & 0.68 & 4.25\\
Auxiliary head 1 & Causal & 3 & 0.73 & 26.49\\
Native & Causal & 3 & \textbf{0.66} & \textbf{2.85}\\\midrule
Native & Bidirectional & 3 & 0.68 & 3.02\\
Native & Bidirectional & 5 & 0.65 & 3.10\\
Native & Causal & 5 & 0.66 & 3.38\\\bottomrule
\end{tabular}
\caption{CosyVoice~2 on LibriTTS test-clean. The first three rows isolate inference routing. The remaining rows vary the training settings with native-head inference.}\label{tab:cv2-routing}
\end{table}

With the native head fixed, block length changes the effect of attention. At $N=3$, changing causal to bidirectional attention raises WER from 2.85\% to 3.02\%. At $N=5$, bidirectional attention gives lower WER than causal attention (3.10\% versus 3.38\%). The choice of training attention therefore depends on block length in this study.

The listening experiment in Table~\ref{tab:cv} varies the deployed horizon $K$. Within each backbone, the three MSMTP listening conditions use the same five-epoch weights and native output head. CosyVoice~2 trains split heads, while CosyVoice~3 trains shared heads and suppresses end-of-speech at draft positions. Comparisons across $K$ measure how changing the decode horizon affects naturalness for those weights. Isolating the effect of training with a different head configuration would require a separate comparison.

For example, at $K=2$ on SEED-TTS Chinese, the five-epoch CosyVoice~3 runs have mean naturalness 4.70 and CER 2.595\%, compared with 4.75 and 1.100\% for the same weights at $K=0$. Table~\ref{tab:matched-edits} identifies insertions as the largest contribution to the additional edits. Listeners judged how natural a clip sounded. They did not mark the position of each transcript error. The paired measurements can therefore identify a trade-off at the level of a decoder setting, while attribution to individual words would require aligned listener annotations.

\FloatBarrier
\end{document}